\documentclass[a4paper,11pt]{article}
\pdfoutput=1 % pdflatex: all figures are in pdf format

\usepackage{jcappub} % loads amsmath, amssymb, graphicx, natbib (numbers), hyperref
\usepackage[T1]{fontenc}
\usepackage{lmodern} % vector fonts with T1 encoding

\usepackage{bm}
\usepackage{xspace}
\usepackage{enumitem}
\usepackage{subfig}
\usepackage{placeins} % \FloatBarrier
\usepackage{array}
\usepackage[nameinlink]{cleveref}

\crefname{section}{section}{sections}
\Crefname{section}{Section}{Sections}
\crefname{subsection}{section}{sections}
\Crefname{subsection}{Section}{Sections}
\crefname{appendix}{appendix}{appendices}
\Crefname{appendix}{Appendix}{Appendices}
\crefname{figure}{figure}{figures}
\Crefname{figure}{Figure}{Figures}
\crefname{table}{table}{tables}
\Crefname{table}{Table}{Tables}
\crefname{equation}{eq.}{eqs.}
\Crefname{equation}{Equation}{Equations}
\crefname{enumi}{item}{items}

\newcommand{\ofour}{O\ensuremath{_{\rm IV}}\xspace}
\newcommand{\de}{\mathrm{d}}
\renewcommand{\vec}[1]{\hat{\bm #1}}

\newcommand{\PaperI}{Paper~I~\cite{2016MNRAS.463.3674H}\xspace}
\newcommand{\PaperII}{Paper~II~\cite{2016MNRAS.463.3686B}\xspace}
\newcommand{\PaperIII}{Paper~III~\cite{2017MNRAS.464.4747C}\xspace}

\title{SKA weak lensing IV. Self-calibration of multiplicative shear systematics with SKA and Stage-IV optical surveys}

\author[a,b,c,d,e,f,1]{Roberto Ingrao,\note{Corresponding author.}}
\author[e,f,g,h]{Stefano Camera,}
\author[i]{and Ian Harrison}
\affiliation[a]{Dipartimento di Fisica, Sezione di Astronomia, Universit\`a di Trieste,\\Via Tiepolo 11, 34131 Trieste, Italy}
\affiliation[b]{INFN -- Istituto Nazionale di Fisica Nucleare, Sezione di Trieste,\\Via Valerio 2, 34127 Trieste, Italy}
\affiliation[c]{INAF -- Istituto Nazionale di Astrofisica, Osservatorio Astronomico di Trieste,\\Via Tiepolo 11, 34143 Trieste, Italy}
\affiliation[d]{IFPU -- Institute for Fundamental Physics of the Universe,\\Via Beirut 2, 34151 Trieste, Italy}
\affiliation[e]{Dipartimento di Fisica, Universit\`a degli Studi di Torino,\\Via P.~Giuria 1, 10125 Torino, Italy}
\affiliation[f]{INFN -- Istituto Nazionale di Fisica Nucleare, Sezione di Torino,\\Via P.~Giuria 1, 10125 Torino, Italy}
\affiliation[g]{INAF -- Istituto Nazionale di Astrofisica, Osservatorio Astrofisico di Torino,\\Strada Osservatorio 20, 10025 Pino Torinese, Italy}
\affiliation[h]{Department of Physics \& Astronomy, University of the Western Cape,\\7535 Cape Town, South Africa}
\affiliation[i]{Department of Physics, School of Physical, Chemical and Environmental Sciences, Cardiff University,\\Cardiff CF24 3AA, UK}
\emailAdd{roberto.ingrao@phd.units.it}
\emailAdd{stefano.camera@unito.it}
\emailAdd{HarrisonI@cardiff.ac.uk}

\abstract{We present forecasts for the self-calibration of multiplicative weak lensing shear-calibration systematics through cross-correlations
between radio continuum surveys from the SKA Observatory and Stage-IV optical/near-infrared weak lensing surveys. The analysis is restricted to
multiplicative calibration systematics and does not model intrinsic alignments. Multiplicative shear biases $m$ are modelled as nuisance parameters
with ranges of different orders of magnitude for the optical ($\sim10^{-3}$) and radio ($\sim0.1$) surveys, reflecting the different statistical power
and level of methodological sophistication appropriate for each waveband. For this configuration the combined radio-optical analysis mitigates
calibration-induced shifts and recovers a large fraction of the constraining power lost to marginalisation over the shear-calibration nuisance
parameters. In the idealised SKA2 spectroscopic reference configuration, relative to the Stage-IV optical/near-infrared auto-correlation alone, the
full combination radio-radio, optical-optical, and radio-optical reduces the area of the $(\Omega_c,S_8)$ contour by $58\%$, where \(\Omega_c\) is the
cold-dark matter abundance and \(S_8\) measures the matter-abundance rescaled amplitude of the matter power spectrum. The main gain comes from
combining the Stage-IV optical/near-infrared auto-correlations with the radio--optical cross-correlations, while the SKA-only auto-correlation remains
noise dominated for the least constrained cosmological directions. These results show that the current expected configuration of the SKA will already
be a useful self-calibration data set for Stage-IV optical weak lensing, in advance of the more directly comparable radio weak lensing surveys which
may be done with a future upgrade of the SKA Observatory.}


\begin{document}
\maketitle
\flushbottom

\section{Introduction}\label{sec:introduction}
Weak gravitational lensing is one of the principal probes of the late-time matter distribution and of the cosmic expansion history. Cosmic shear
analyses measure the coherent distortions in the observed shapes of large samples of background galaxies induced by the intervening matter
distribution, and therefore provide sensitivity to both structure growth and geometry. This makes weak lensing a key observable for the study of dark
matter and dark energy (see e.g.~\cite{2003MNRAS.344.1307B,2004MNRAS.353.1176T,2008JCAP...04..013A,2013PhRvL.110o1103C}).

Most weak-lensing measurements have so far been performed at optical and near-infrared wavelengths. Radio weak lensing provides an important
complementary route because the instrumental, calibration, selection, and astrophysical systematics are expected to differ from those affecting
optical surveys. The first tentative cosmic-shear measurements in the radio were obtained from FIRST \cite{2004ApJ...617..794C}, and a number of
efforts since have measured shapes of samples of galaxies in the radio and compared them with those in the
optical~\cite{2016MNRAS.463.3339T,2019MNRAS.488.5420H,2020MNRAS.495.1737H,2025A&A...700A.250L}, though none have achieved a detection of cosmic shear
using the radio data alone (see ref.~\cite{2026aask.bookE.116H} for a recent review). However, Demetroullas \& Brown have reported a tentative
detection of cosmic shear in the cross-correlation of radio and optical shapes~\cite{2016MNRAS.456.3100D}, and have measured galaxy-galaxy lensing
signals using shape information from the radio~\cite{2018MNRAS.473..937D}. In the coming decade, the SKA Observatory (SKAO) is expected to provide the
sensitivity and angular resolution required to make radio weak lensing at $\sim$GHz wavelengths a competitive cosmological
probe~\cite{2015aska.confE..23B,2026aask.bookE.116H}.

This paper is the fourth in the SKA weak-lensing series. \PaperI forecasted the cosmological constraining power of SKA weak-lensing surveys and showed
that the first phase of the SKA (referred to there as `SKA1') could be competitive with Stage-III surveys, while a future expansion of the SKA
(`SKA2') could become competitive with Stage-IV optical surveys. \PaperII developed a simulation pipeline for SKA weak-lensing source populations and
survey optimisation, finding a survey of $5,000$deg$^2$ using the higher frequency SKA-Mid Band 2 (950-1760 MHz) delivered the best cosmological
constraints in a 10,000 hour nominal survey time. \PaperIII used Fisher forecasts to show that cross-correlations between radio and optical shear
samples can strongly mitigate systematics that are uncorrelated between the two experiments.

Here we revisit the multiplicative shear-calibration part of that programme with a sampling-based likelihood analysis, and with updated assumptions
about which SKA surveys will be available for cross-correlations. We focus on the cross-correlation between `SKA1' -- by which we specifically mean
the 197-dish version of SKA-Mid, with the set of baselines referred to as Array Assembly 4 (AA4) in the SKAO staged delivery memo
\cite{seethapuram_sridhar_2026_22827615}. We also make forecasts for a second case in which we have access to SKA2, the 2000 dish proposed future
extension to SKA-Mid. For SKA2 we also assume spectroscopic redshifts are available and this case is used as a controlled validation and far-future
reference, rather than as the central forecast. This ordering separates three questions: whether the self-calibration method works in an intentionally
pessimistic inflated-bias scenario; how much of the constraining power is retained in SKA1; and how the answer changes when moving from
photometric-quality to spectroscopic-quality radio redshift information.

The paper is organised as follows. In \cref{sec:weaklensing} we summarise the cross-experiment weak-lensing formalism and the treatment of
multiplicative calibration systematics. In \cref{sec:survey_configurations} we define the \ofour, SKA1, and SKA2 source distributions, including the
photometric- and spectroscopic-redshift variants used in the forecasts. \Cref{sec:sampling} describes the likelihood and sampling strategy.
\Cref{sec:results} presents, in sequence, the preliminary high-$m$ validation, the transition from the pessimistic inflated-bias scenario to the
asymmetric calibration assumption, the SKA1-focused forecasts, and the SKA2 far-future comparison. We conclude in \cref{sec:conclusions}.

\section{Weak-lensing and cross-experiment observables}\label{sec:weaklensing}
Gravitational lensing distorts the observed images of background sources through the deflection of photon trajectories by intervening gravitational
potentials. In the weak-lensing limit, the mapping between source and image angular coordinates is described by the distortion matrix
\begin{equation}
    \frac{\partial \vec{\theta}_{\rm S} }{\partial \vec{\theta}_{\rm I}} =  \begin{pmatrix}
   1 - \kappa - \gamma_1 & - \gamma_2 \\
   - \gamma_2 & 1 - \kappa + \gamma_1
   \end{pmatrix},
\end{equation}
where $\kappa$ is the convergence and $\gamma=\gamma_1+i\gamma_2$ is the complex shear. Cosmic shear analyses use correlations of the shear field in
tomographic redshift bins to constrain the matter power spectrum and the lensing geometry.

\subsection{Angular power spectra}\label{sec:cross_spectra}
We consider angular power spectra $C_\ell^{X_iY_j}$ between shear catalogues from experiments $X$ and $Y$, with $i$ and $j$ denoting tomographic
redshift bins. Under the Limber approximation,
\begin{equation}
    C_\ell^{X_iY_j} = \int \frac{\de \chi}{\chi^2}\, W^{X_i}(\chi)\,W^{Y_j}(\chi)\,P_{\delta\delta}\left(k=\frac{\ell+1/2}{\chi},z(\chi)\right),
    \label{eq:angular_power_spectra_revised}
\end{equation}
where $P_{\delta\delta}$ is the matter power spectrum. The lensing kernel for bin $i$ of survey $X$ is
\begin{equation}
    W^{X_i}(\chi) = \frac{3H_0^2\Omega_{{\rm m},0}}{2c^2}\,[1+z(\chi)]\,\chi\int_\chi^\infty \de\chi'\,\frac{\chi'-\chi}{\chi'}\,n_{X_i}(\chi'),
    \label{eq:lensing_kernel_revised}
\end{equation}
with $n_{X_i}$ normalised to unit integral.

For a Gaussian covariance, the covariance between two angular spectra is
\begin{align}
    {\rm Cov}\left(C_\ell^{X_iY_j},C_{\ell'}^{X'_kY'_l}\right) =
    \frac{\widehat{C}_{\ell}^{X_iX'_k}\,\widehat{C}_{\ell}^{Y_jY'_l}
    +\widehat{C}_{\ell}^{X_iY'_l}\,\widehat{C}_{\ell}^{Y_jX'_k}}
    {(2\,\ell+1)\,\Delta\ell\,f_{\rm sky}}\,\delta_{\ell\ell'}^K,
    \label{eq:gaussian_covariance_revised}
\end{align}
where $\widehat{C}_\ell=C_\ell+N_\ell$, with $N_\ell$ the noise spectrum. Since the surveys considered here do not share a common footprint, we adopt
a conservative prescription in which a single sky fraction, equal to the smaller of the two survey sky fractions,
\begin{equation}
    f_{\rm sky}=\min\left(f_{\rm sky}^{\rm SKA},f_{\rm sky}^{\rm OIV}\right),
    \label{eq:fsky_rule}
\end{equation}
is used for every element of the covariance, including those built from the spectra of a single experiment. Since only two experiments enter the
analysis, this reduces to $\min\left(f_{\rm sky}^{\rm SKA},f_{\rm sky}^{\rm OIV}\right)$ for every element involving both experiments, and to the sky
fraction of the single experiment otherwise. This assumes that the smaller survey is fully contained within the larger one and neglects the mode
coupling induced by partially overlapping masks, both of which are appropriate at the level of a forecast.

For auto-correlations we use the standard shape-noise term
\begin{equation}
    N_\ell^{X_iX_j}=\frac{\sigma_\epsilon^2}{\bar n_{X_i}}\delta_{ij}^K,
\end{equation}
where $\sigma_\epsilon=0.3$ is the intrinsic ellipticity dispersion per component, taken to be the same for the radio and the optical samples
following \PaperI, and $\bar n_{X_i}$ is the source density of bin $i$ expressed in inverse steradians. The noise terms are not rescaled by the
calibration factors introduced in \cref{sec:systematics}, since in practice the ellipticity dispersion is estimated directly from the observed shape
catalogue and therefore already includes the calibration.

For radio--optical cross-correlations we retain the \PaperI treatment in which the cross-noise depends on the number density of sources common to the
two catalogues,
\begin{equation}
    N_\ell^{X_iY_j}=\frac{n_{\rm gal}^{X_iY_j}}{n_{\rm gal}^{X_i}n_{\rm gal}^{Y_j}}\sigma_\epsilon^2.
    \label{eq:cross_noise_revised}
\end{equation}
The radio--optical matching fraction expected for the surveys considered here is poorly constrained, so we adopt the most conservative choice
compatible with the physical bound $n_{\rm gal}^{X_iY_j}\le\min(n_{\rm gal}^{X_i},n_{\rm gal}^{Y_j})$, namely
\begin{equation}
    n_{\rm gal}^{X_iY_j}
    =\min\left(n_{\rm gal}^{X_i},n_{\rm gal}^{Y_j}\right),
    \label{eq:ngal_cross_rule}
\end{equation}
corresponding to complete containment of the sparser sample within the denser one. With this choice \cref{eq:cross_noise_revised} reduces to
$N_\ell^{X_iY_j}=\sigma_\epsilon^2/\max(n_{\rm gal}^{X_i},n_{\rm gal}^{Y_j})$, so that the cross-noise saturates at the shape noise of the denser of
the two samples. \Cref{eq:cross_noise_revised} further assumes that the intrinsic ellipticities of a common source measured at the two wavelengths are
perfectly correlated; any decorrelation between radio and optical shapes would reduce the cross-noise below this value. Both assumptions therefore act
in the direction of underestimating the cross-correlation signal-to-noise, and the gains reported in \cref{sec:results} are conservative in this
respect.

The multipole range is kept fixed to $20\leq\ell\leq3000$, as in \PaperIII, so that changes in the results are driven by survey assumptions and
systematics modelling rather than by a change in angular-scale cuts. The range is sampled in $20$ logarithmically spaced bands, and $\Delta\ell$ in
\cref{eq:gaussian_covariance_revised} denotes the width of the corresponding band.

\subsection{Multiplicative shear-calibration systematics}\label{sec:systematics}
Following \PaperIII, we split shear systematics into additive and multiplicative components,
\begin{equation}
    \gamma^{\rm obs}(\vec\theta,z)=\left[1+m(z)\right]\gamma(\vec\theta,z)+\gamma^{\rm add}(\vec\theta,z),
    \label{eq:obs_shear_revised}
\end{equation}
where $m(z)$ is the multiplicative calibration bias, which Stage-IV surveys must control at the sub-per-cent level \cite{2013MNRAS.429..661M}; see
Mandelbaum~\cite{2018ARA&A..56..393M} for a review. In optical surveys $m$ is
calibrated with blind challenges and dedicated image simulations \cite{2006MNRAS.368.1323H,2007MNRAS.376...13M,2015MNRAS.450.2963M,
2017MNRAS.467.1627F,2019A&A...627A..59E,2022MNRAS.509.3371M,
2023A&A...670A.100L}, or self-calibrated from the data themselves through
metacalibration and metadetection \cite{2017arXiv170202600H, 2017ApJ...841...24S,2020ApJ...902..138S}. Cross-correlations with independent lensing
tracers, such as CMB lensing, provide an external handle \cite{2017PhRvD..95l3512S,2025JCAP...07..001K}. In the radio band, shape measurement carried
out directly on interferometric visibilities yields multiplicative biases comparable to those of ground-based optical methods
\cite{2016MNRAS.463.1881R,2018MNRAS.476.2053R}, and has been tested on pathfinder data \cite{2020MNRAS.495.1737H}. Radio--optical cross-correlations
offer a further route to mitigating shear systematics \cite{2015aska.confE..23B,2016MNRAS.463.3674H,2017MNRAS.464.4747C}. Additive effects are
expected to be strongly suppressed in cross-correlations between independent experiments \cite{2017MNRAS.464.4747C} and are not the focus of this
work. Multiplicative calibration terms instead rescale both auto- and cross-spectra by the product of the calibration factors of the two samples
entering the correlation,
\begin{equation}
    C_\ell^{X_iY_j}\rightarrow
    \left(1+m_{X_i}\right)\left(1+m_{Y_j}\right)C_\ell^{X_iY_j},
    \label{eq:multiplicative_spectra_revised}
\end{equation}
which reduces to the familiar $1+m_{X_i}+m_{Y_j}$ scaling in the limit $|m|\ll1$. We retain the exact product form throughout, so that the modelling
remains valid also when $|m|$ is not small, in which case the cross term $m_{X_i}m_{Y_j}$ is not negligible with respect to the statistical precision
of the forecasts. We assign an independent nuisance parameter to each survey and redshift bin entering a given run, and marginalise over these
parameters jointly with cosmology.

The paper uses two calibration-bias forecast assumptions. The first is a deliberately conservative inflated-bias scenario, in which the nuisance
amplitudes are allowed to be of order $|m|\sim0.1$ for both the radio and optical samples. It is retained because it reproduces the scale of the
\PaperIII validation exercise, makes the induced parameter shifts visually clear, and tests whether the likelihood can reabsorb a large coherent
calibration error without falsely tightening cosmology. We do not treat this as the expected calibration performance of Stage-IV weak-lensing
catalogues. In the runs where a calibration bias is injected in the data but not included in the model (R5--R8 of
\cref{tab:posterior_values_all_cosmo}), the multiplicative biases are drawn randomly, uniformly and independently for each survey and tomographic bin,
with amplitudes of order $0.1$.

The second assumption is used for the realistic multi-tracer forecasts using SKA1: the optical \ofour{} residual calibration is taken to be of order
$|m_{\rm OIV}|\sim10^{-3}$, motivated by current Stage-IV optical shear-calibration expectations, while the SKA nuisance amplitudes remain
conservatively broad, of order $|m_{\rm SKA}|\sim0.1$. We refer to this in what follows as the \emph{asymmetric} calibration assumption. In the
figures and tables the compact label ``low-$m$'' is retained for these runs, and should be read as shorthand for the asymmetric assumption rather than
as a statement about the radio calibration. In the narrative below, the high-$m$ SKA2 spectroscopic-redshift run is therefore a pessimistic
inflated-bias reference and far-future validation case, while the low-$m$ SKA1/SKA2 forecasts provide the science results.

The self-calibration mechanism operates through two distinct channels. First, with $N$ tomographic bins per survey the model contains $2N$
multiplicative parameters but $N(2N+1)$ independent spectra, each with an $\ell$-dependence fixed by the lensing kernels; since the cross-spectra
depend on the calibration parameters through a different bin-pair structure than the auto-spectra, the calibration and cosmological amplitude
directions are not fully degenerate. Second, in the baseline forecasts the tight optical prior effectively fixes $m_{{\rm OIV},i}$, and the
radio--optical cross-spectra then propagate that external calibration information onto the radio sample, whose own nuisance range remains
conservative. The second channel is specific to the asymmetric calibration assumption adopted here and is, in practice, the dominant one for the SKA1
configuration.

Throughout this work we deliberately restrict the systematics modelling to multiplicative shear calibration and do not include intrinsic alignments.
This is a scope choice rather than an approximation: the self-calibration mechanism studied here relies only on the fact that the radio and optical
calibration errors are generated by independent instruments and pipelines, and is in this sense agnostic to the astrophysical content of the shear
signal. Intrinsic alignments are not suppressed in radio--optical cross-correlations in the same way as instrumental systematics, since they depend on
the correlation between the intrinsic shapes of the same galaxies measured at the two wavelengths, which is currently poorly constrained
\cite{2011MNRAS.410.2057B,2011ApJ...735L..23B,2015MNRAS.451..383W,2018MNRAS.474..460W,2022MNRAS.511.3844H}. A joint marginalisation over alignment and
calibration parameters would therefore degrade the gains quoted here by an amount that cannot be reliably estimated at present, and we defer it to
future work. The gains presented below should accordingly be read as the calibration-only component of the multi-tracer improvement.

% ======================================================================

\section{Survey configurations and source redshift distributions}
\label{sec:survey_configurations}

We consider joint weak-lensing forecasts between a Stage-IV optical/near-infrared weak-lensing sample, hereafter \ofour, and radio weak-lensing
samples representative of the currently under-construction SKA1 and the future proposed SKA2. The \ofour sample is a \emph{Euclid}-/Rubin-motivated
optical benchmark with a high effective source density and photometric redshift information; it should not be read as an analysis of \emph{Euclid}
data products. The SKA samples are labelled by survey phase and by the redshift information assumed in the forecast. The \ofour{} label denotes a
generic Stage-IV optical benchmark rather than a specific mission data product \cite{EuclidMissionOverview,EuclidWideSurvey,LSSTDESC2018}.

The aim of this section is to define the source redshift distributions entering the lensing kernels and the corresponding tomographic selections. We
consider five redshift-distribution configurations:

\begin{enumerate}[leftmargin=1.6em, labelsep=0.4em, align=left,
                  topsep=4pt, itemsep=2pt, parsep=0pt]
    \item \ofour{}: a photometric Stage-IV optical weak-lensing sample.
    \item SKA2 spec-$z$: a spectroscopic-quality reference sample, used as
          an idealised far-future and inflated-bias configuration.
    \item SKA2 large mix: a large-area mixed photo--spectroscopic sample.
    \item SKA1 MD mix: a Medium-Deep mixed photo--spectroscopic sample,
          used as the realistic Phase-1 configuration.
    \item SKA1 MD spec-$z$: a Medium-Deep spectroscopic-quality limit, used
          to isolate the effect of the radio redshift information at fixed survey depth and area.
\end{enumerate}

\begin{figure}[tbp]
\centering

\subfloat[\ofour photometric sample.]{
    \includegraphics[width=0.47\textwidth]{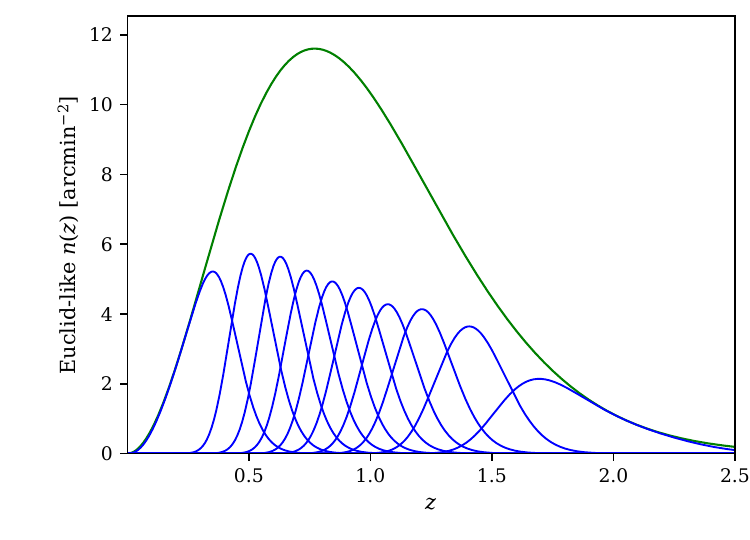}
}
\hfill
\subfloat[SKA2 spec-$z$ reference sample.]{
    \includegraphics[width=0.47\textwidth]{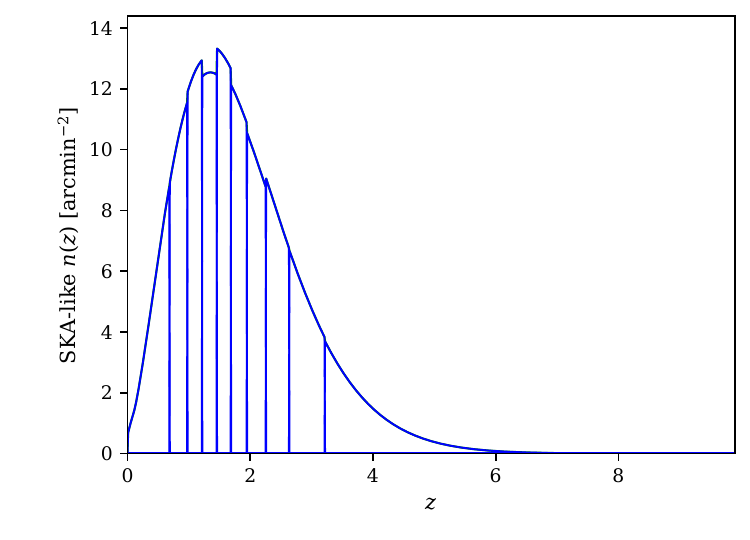}
}

\vspace{0.8em}

\subfloat[SKA2 large-area mixed photo/spec-$z$ sample.]{
    \includegraphics[width=0.47\textwidth]{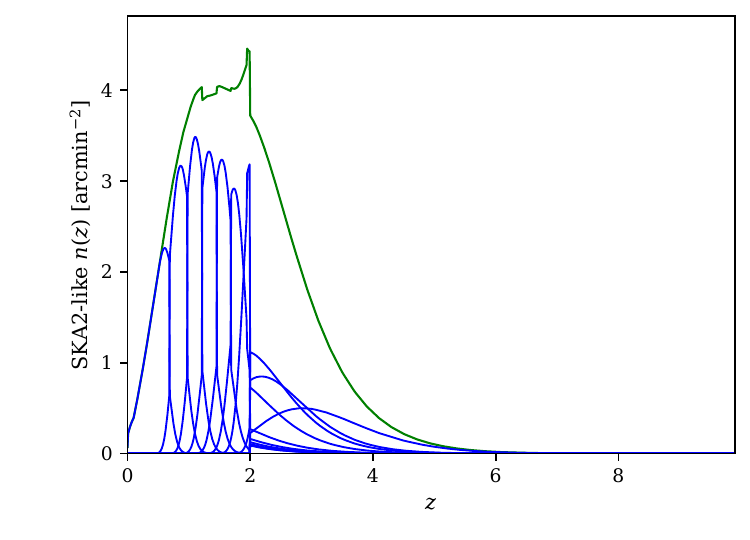}
}
\hfill
\subfloat[SKA1 Medium-Deep mixed photo/spec-$z$ sample.]{
    \includegraphics[width=0.47\textwidth]{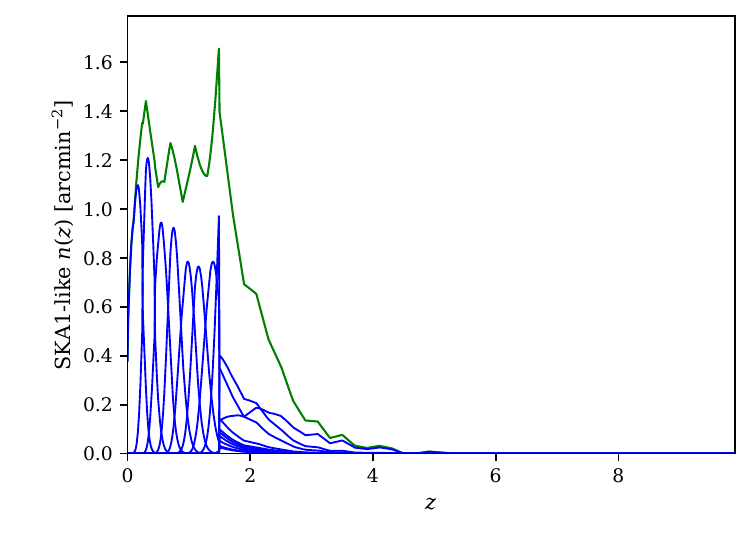}
}

\caption{
Source redshift distributions adopted in the forecasts. Top left: the \ofour photometric weak-lensing sample, with parent distribution divided in ten
equal-number tomographic distributions obtained with the photometric-redshift model of \cref{eq:photoz_pdf}. Top right: SKA2 spectroscopic-redshift
reference sample, where tomography is defined directly in true redshift. Bottom left: SKA2 large-area mixed photo--spectroscopic sample. Bottom right:
SKA1 Medium-Deep mixed photo--spectroscopic sample. For the mixed radio cases, the plotted distributions are shown as functions of estimated redshift
$z_{\rm est}$, with tomographic bins defined in $z_{\rm est}$; the corresponding true-redshift distributions are used in the lensing kernels through
\cref{eq:ska_mixed_nz}. All panels display the full ten-bin set; where required in the full-parameter forecasts, adjacent bins are combined to reduce
the size of the data vector. }
\label{fig:nz_distributions}
\end{figure}

The specifications adopted in the forecasts are summarised in \cref{tab:survey_specs}. All distributions shown in \cref{fig:nz_distributions} are
displayed with the full ten-bin tomographic set. In the full-parameter cosmological runs discussed below, adjacent tomographic bins are combined when
required to keep the size of the data vector computationally manageable. The SKA1 configuration follows the Medium-Deep weak-lensing survey discussed
by the SKA Cosmology Science Working Group~\cite{SKACosmologyScienceWorkingGroup2020}, following the optimisation in \PaperII.

Applying \cref{eq:fsky_rule} to these specifications, the whole covariance is evaluated at $f_{\rm sky}=0.12$ in the SKA1 Medium-Deep configurations
and at $f_{\rm sky}=0.36$, set by \ofour{}, in the SKA2 configurations. In the figures and tables, the subscript ``photo.'' on the SKA samples denotes
the mixed photometric--spectroscopic configurations of \cref{tab:survey_specs} ($f_{\rm spec}=0.15$ for SKA1 and $f_{\rm spec}=0.5$ for SKA2), while
``spec.'' denotes the spectroscopic-quality limit. No purely photometric radio configuration is considered.

\begin{table}[tbp]
\centering
\caption{
Survey and redshift-distribution specifications used in the forecasts. The \ofour sample is treated as a photometric Stage-IV optical/near-infrared
weak-lensing sample. The SKA2 spectroscopic-quality case is retained as an idealised far-future reference and as a controlled inflated-bias test of
multiplicative-bias self-calibration. The SKA2 large-area and SKA1 Medium-Deep mixed photo--spectroscopic samples are used to assess more realistic
redshift-information scenarios, with the SKA1 Medium-Deep case representing the main Phase-1 configuration. The sky fractions listed are those of each
individual survey; following the conservative prescription of \cref{eq:fsky_rule}, the whole covariance is evaluated at the smaller of the two. The
overlap column gives the area common to the radio and optical samples, taken as the lesser of the two survey areas. The SKA2 area adopted here is more
conservative than the $3\pi$ steradian assumption of \PaperI. All configurations use $20\le\ell\le3000$ in $20$ logarithmically spaced bands.
}
\label{tab:survey_specs}
\small
\setlength{\tabcolsep}{3pt}
\begin{tabular*}{\textwidth}{@{\extracolsep{\fill}}lcccccccc@{}}
\hline
Configuration
& Area
& $f_{\rm sky}$
& Overlap
& $\bar n_{\rm gal}$
& $\sigma_\epsilon$
& $f_{\rm spec}$
& Redshift model
& Tomography
\\
& $[{\rm deg}^2]$
&
& $[{\rm deg}^2]$
& $[{\rm arcmin}^{-2}]$
&
&
&
&
\\
\hline
\ofour
& $\simeq 15000$ & $0.36$ & -- & $30$ & $0.3$ & $0$ & photo-$z$ & 10 bins \\
SKA2 spec-$z$
& $\simeq 20000$ & $0.48$ & $15000$ & $10$ & $0.3$ & $1$ & spec.-quality & 10 bins \\
SKA2 large mix
& $\simeq 20000$ & $0.48$ & $15000$ & $10$ & $0.3$ & $0.5$ & photo/spec-$z$ & 10 bins \\
SKA1 MD mix
& $5000$ & $0.12$ & $5000$ & $2.7$ & $0.3$ & $0.15$ & photo/spec-$z$ & 10 bins \\
SKA1 MD spec-$z$
& $5000$ & $0.12$ & $5000$ & $2.7$ & $0.3$ & $1$ & spec.-quality & 10 bins \\
\hline
\end{tabular*}
\end{table}

For the \ofour parent source distribution we use the standard functional form \cite{Smail1994}
\begin{equation}
n_{\rm OIV}(z)
=
\bar n_{\rm OIV}
\left(
\frac{z}{z_{\rm m}/\sqrt{2}}
\right)^2
\exp\left[
-
\left(
\frac{z}{z_{\rm m}/\sqrt{2}}
\right)^{3/2}
\right],
\label{eq:oiv_smail_nz}
\end{equation}
with $\bar n_{\rm OIV}=30\,{\rm arcmin}^{-2}$ and $z_{\rm m}=0.9$, where the functional form is understood to be normalised to unit integral, so that
$\bar n_{\rm OIV}$ sets the total source density.

The \ofour tomographic slicing is performed in photometric redshift. We model the probability that a galaxy at true redshift $z$ is assigned a
photometric redshift $z_{\rm ph}$ as
\begin{align}
p_{\rm ph}(z_{\rm ph}|z)
&=
\frac{1-f_{\rm out}}
{\sqrt{2\pi}\,\sigma_{\rm b}(1+z)}
\exp\left\{
-\frac{1}{2}
\left[
\frac{z-z_{\rm ph}-z_{\rm b}}
{\sigma_{\rm b}(1+z)}
\right]^2
\right\}
\nonumber\\
&\quad+
\frac{f_{\rm out}}
{\sqrt{2\pi}\,\sigma_{\rm o}(1+z)}
\exp\left\{
-\frac{1}{2}
\left[
\frac{z-z_{\rm ph}-z_{\rm o}}
{\sigma_{\rm o}(1+z)}
\right]^2
\right\}.
\label{eq:photoz_pdf}
\end{align}
Here $f_{\rm out}$ is the outlier fraction, while $\sigma_{\rm b}$ and $\sigma_{\rm o}$ control the scatter of the main and outlier components. We
adopt the parameters of Blanchard et al.~\cite{Blanchard2020},
\begin{equation}
f_{\rm out}=0.1,
\qquad
\sigma_{\rm b}=\sigma_{\rm o}=0.05,
\qquad
z_{\rm b}=0,
\qquad
z_{\rm o}=0.1 .
\label{eq:photoz_params}
\end{equation}
Note that with $\sigma_{\rm b}=\sigma_{\rm o}$ the second component of \cref{eq:photoz_pdf} describes a population shifted by $z_{\rm o}$ rather than
a catastrophic-failure tail. The probability that a source at true redshift $z$ is assigned to the $i$th photometric bin is
\begin{equation}
P^i_{\rm OIV}(z)
=
\int_{z^i_{\rm ph,min}}^{z^i_{\rm ph,max}}
\de z_{\rm ph}\,
p_{\rm ph}(z_{\rm ph}|z),
\label{eq:oiv_bin_probability}
\end{equation}
and the corresponding true-redshift distribution entering the lensing kernel is
\begin{equation}
n^i_{\rm OIV}(z)
=
\frac{
n_{\rm OIV}(z) P^i_{\rm OIV}(z)
}{
\int \de z\,
n_{\rm OIV}(z) P^i_{\rm OIV}(z)
}.
\label{eq:oiv_tomo_nz}
\end{equation}
The ten \ofour bin edges are chosen so that the tomographic bins are equally populated.

For the radio samples, the spectroscopic-quality case is treated as an idealised limit in which tomographic selection is performed directly in true
redshift. The selection function of the $i$th spectroscopic bin is
\begin{equation}
P^i_{\rm spec}(z)
=
\Theta(z-z^i_{\rm min})
\Theta(z^i_{\rm max}-z),
\label{eq:ska_spec_selection}
\end{equation}
where $\Theta$ is the Heaviside step function, and the corresponding tomographic distribution is
\begin{equation}
n^i_{\rm SKA,spec}(z)
=
\frac{
n_{\rm SKA}(z) P^i_{\rm spec}(z)
}{
\int \de z\,
n_{\rm SKA}(z) P^i_{\rm spec}(z)
}.
\label{eq:ska_spec_nz}
\end{equation}
This configuration is used both for SKA2 and, in the low-$m$ forecasts, for SKA1. It is not the main Phase-1 prediction, but rather a controlled
reference case for testing the response of the multi-tracer likelihood to multiplicative calibration biases and an idealised limit on the radio
redshift information.

For the mixed photo--spectroscopic radio configurations, the numerical forecasts use tabulated estimated-redshift distributions, shown in
\cref{fig:nz_distributions}, that already include the assumed mixture of radio sources with photometric-quality and spectroscopic-quality redshift
information. The following equations define the corresponding effective selection model, rather than introducing an additional free parameter to be
varied in the forecast. If a fraction $f_{\rm spec}$ of the radio weak-lensing sources has spectroscopic-quality redshifts, and the remaining fraction
$1-f_{\rm spec}$ has photometric redshifts, the selection probability for a bin defined in estimated redshift $z_{\rm est}$ is
\begin{align}
P^i_{\rm mix}(z)
&=
f_{\rm spec}
\Theta(z-z^i_{\rm est,min})
\Theta(z^i_{\rm est,max}-z)
\nonumber\\
&\quad+
(1-f_{\rm spec})
\int_{z^i_{\rm est,min}}^{z^i_{\rm est,max}}
\de z_{\rm est}\,
p_{\rm ph}(z_{\rm est}|z).
\label{eq:mixed_selection}
\end{align}
We adopt the spectroscopic fractions of \PaperI, obtained from H\,\textsc{i} 21\,cm line detections, namely $f_{\rm spec}=0.15$ for SKA1 and $f_{\rm
spec}=0.5$ for SKA2, applied uniformly in redshift. The true-redshift distribution entering the weak-lensing kernel is therefore
\begin{equation}
n^i_{\rm SKA,mix}(z)
=
\frac{
n_{\rm SKA}(z) P^i_{\rm mix}(z)
}{
\int \de z\,
n_{\rm SKA}(z) P^i_{\rm mix}(z)
}.
\label{eq:ska_mixed_nz}
\end{equation}
In the mixed cases, the bin edges are chosen in estimated redshift by requiring equal numbers of galaxies in the tabulated mixed estimated-redshift
distribution. The plotted mixed distributions in \cref{fig:nz_distributions} are shown as functions of $z_{\rm est}$, while the likelihood uses the
corresponding true-redshift distributions of \cref{eq:ska_mixed_nz} in the lensing kernels.

\Cref{fig:nz_distributions} shows the source redshift distributions used in the forecasts. The \ofour panel shows the optical photometric reference
sample and its ten tomographic distributions. The SKA2 spec-$z$ only panel shows the idealised spectroscopic-quality reference case. The two remaining
panels show the mixed photo--spectroscopic radio configurations: SKA2 large area and SKA1 Medium-Deep.

\section{Likelihood and sampling}\label{sec:sampling}
For a parameter vector $\bm\theta$ containing cosmological and nuisance parameters, we use the Gaussian log-likelihood
\begin{equation}
     -2\ln L(\bm\theta)=\sum_{\ell,\ell'}\left[\bm d_\ell-\bm m_\ell(\bm\theta)\right]^{\rm T}
     \mathbf{K}_{\ell\ell'}^{-1}
     \left[\bm d_{\ell'}-\bm m_{\ell'}(\bm\theta)\right].
    \label{eq:likelihood_revised}
\end{equation}
Here $\bm\theta$ denotes the vector of sampled parameters, not to be confused with the angular position $\vec\theta$ of \cref{sec:weaklensing}, and
$\mathbf{K}_{\ell\ell'}$ is the covariance of \cref{eq:gaussian_covariance_revised}, which is diagonal in $\ell$ under the Gaussian approximation and
is evaluated at the fiducial cosmology and held fixed during sampling.

The data vector contains the unique entries of the tomographic angular-power-spectrum block matrix,
\begin{equation}
    \mathbf{C}^{\rm tot}_\ell =
    \begin{pmatrix}
    C_\ell^{X_iX_j} & C_\ell^{X_iY_j}\\
    C_\ell^{Y_iX_j} & C_\ell^{Y_iY_j}
    \end{pmatrix},
    \label{eq:block_spectra_revised}
\end{equation}
where the multi-tracer case uses both auto- and cross-correlations, the cross-only case uses only $C_\ell^{X_iY_j}$, and the auto-correlation
baselines use a single experiment. In the notation used throughout, $X\times Y$ denotes the cross-only data vector, containing $C_\ell^{X_iY_j}$
alone, while $X+Y$ denotes the full multi-tracer data vector, containing both auto- and cross-spectra.

The matter power spectrum is computed with the Core Cosmology Library (\textsc{ccl}~\cite{Chisari2019}), using the Eisenstein \&
Hu~\cite{EisensteinHu1998} fitting function for the linear transfer function and the \textsc{halofit} prescription \cite{Smith2003,Takahashi2012} for
the nonlinear corrections. Neutrinos are taken to be massless throughout. The fitting-function transfer model is accurate at the per-cent level with
respect to a full Boltzmann calculation, and the \textsc{halofit} calibration is not tuned to the full $w_0$--$w_a$ range sampled here; since all
configurations entering a given gain comparison use the same prescription, both affect the absolute constraining power rather than the relative
comparisons that are the subject of this paper.

The vector of cosmological parameters is
\begin{equation}
    \bm\theta_{\rm cosmo}=\{\Omega_c,\Omega_b,h,n_s,\sigma_8,w_0,w_a\},
\end{equation}
augmented by one multiplicative-bias parameter per redshift bin and experiment. The top-hat ranges used for these nuisance parameters implement the
forecast assumptions described in \cref{sec:systematics}: the validation runs allow order-$0.1$ multiplicative amplitudes for all samples, while the
realistic baseline runs use an order-$10^{-3}$ optical residual for \ofour{} and retain an order-$0.1$ broad range for SKA. The fiducial cosmology and
the cosmological sampling ranges are held fixed across all configurations entering a given gain comparison, so that the comparison between SKA1, SKA2,
photometric, and spectroscopic $n(z)$ assumptions is not mixed with changes in prior volume. The only exception is the set of high-$m$ runs in which
the injected calibration bias is not modelled: there the cosmological ranges are widened, as detailed in appendix~\ref{app:priors}, so that the
strongly displaced posterior is not truncated by the prior boundary. Those runs are compared only against each other.

Validation chains are run with \textit{emcee} \cite{ForemanMackey2013}, while the baseline forecasts use \textit{nautilus} \cite{nautilus}, which is
substantially more efficient for the full multi-tracer likelihood. Appendix~\ref{app:sampler} verifies that the change of sampler introduces no
systematic shift.

\section{Results}\label{sec:results}

\begin{figure}[tbp]
    \centering
    \subfloat[Full validation set.]{
        \includegraphics[width=0.48\textwidth]{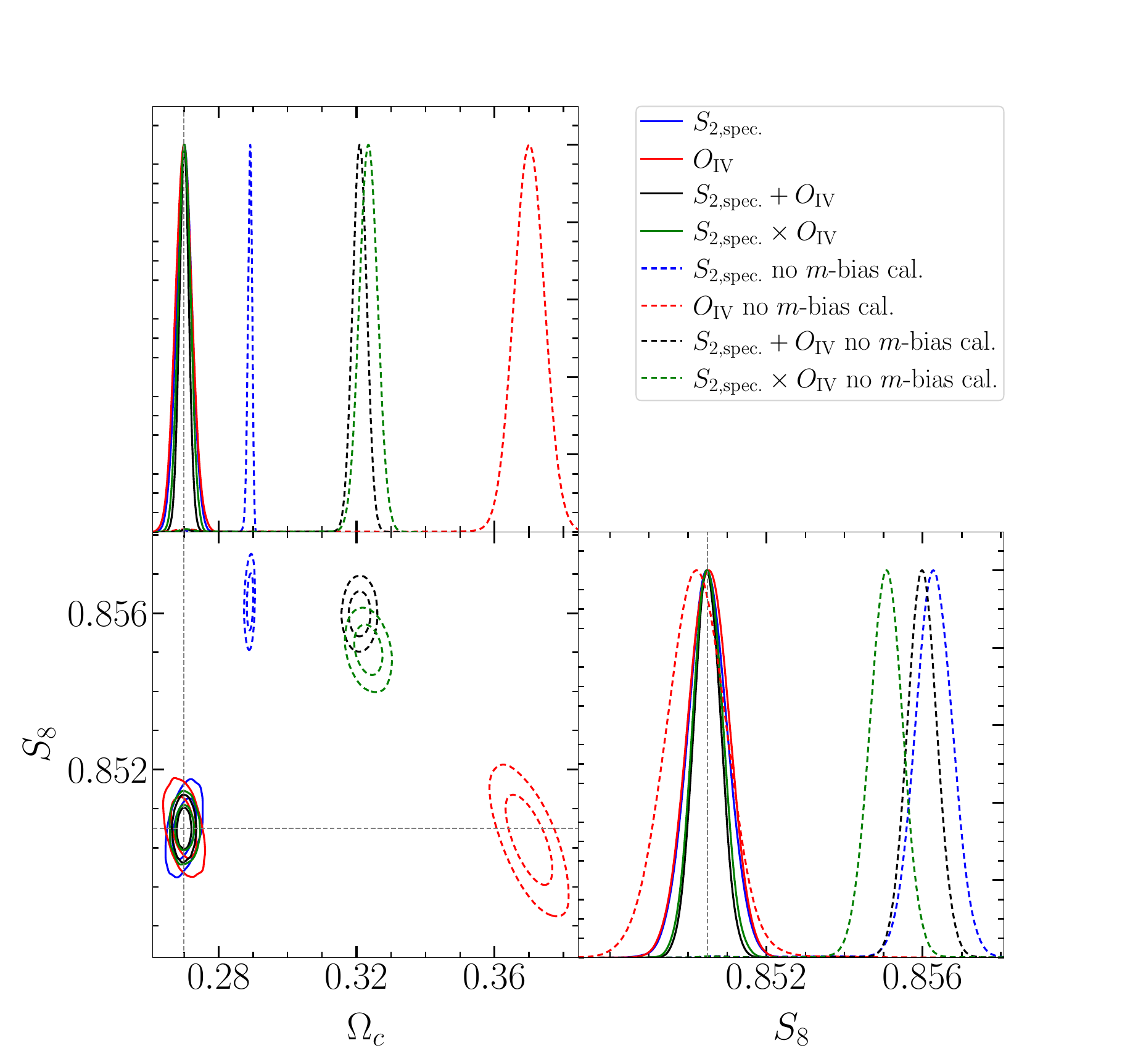}
    }
    \hfill
    \subfloat[Self-calibrated subset.]{
        \includegraphics[width=0.48\textwidth]{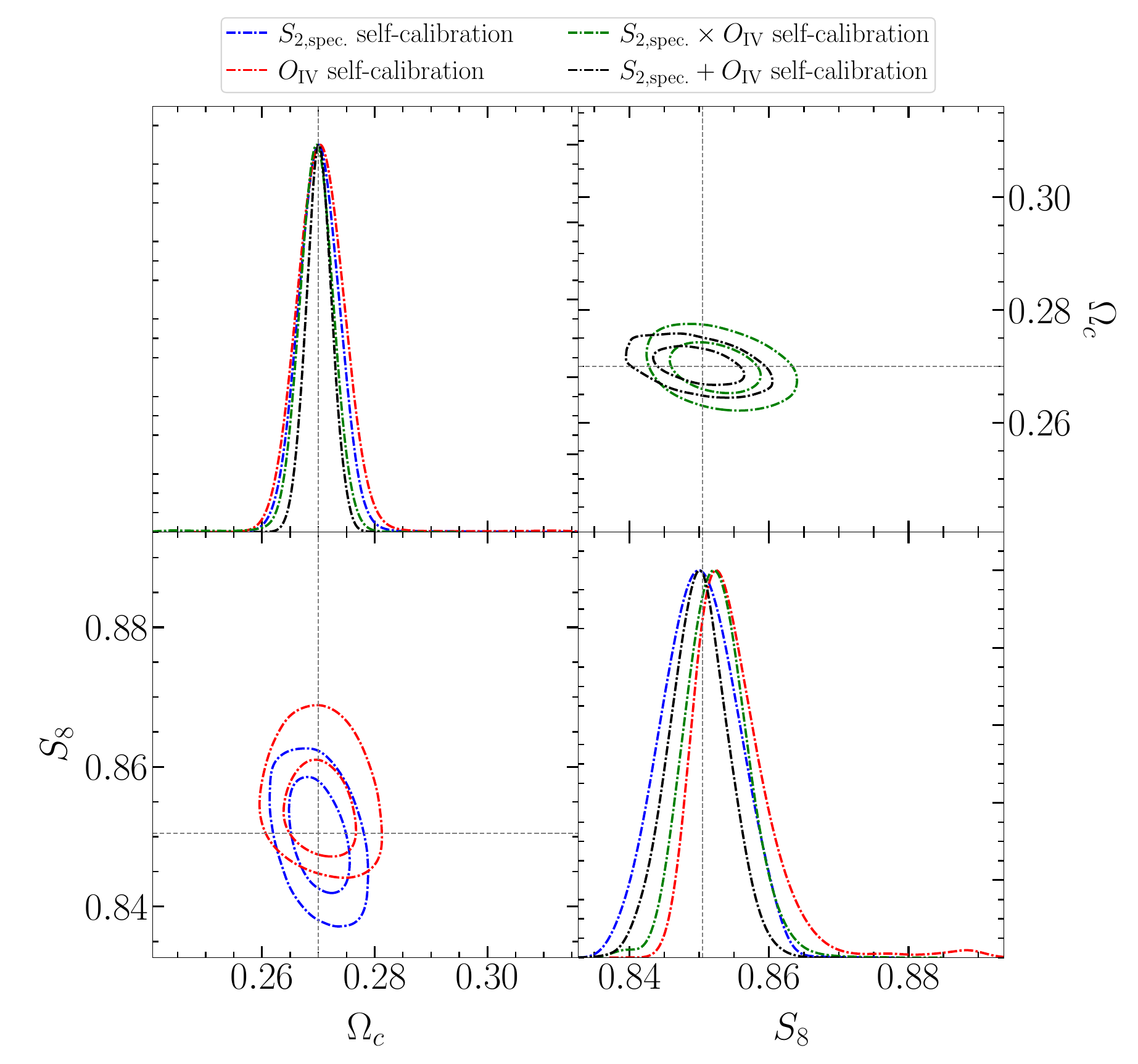}
    }
    \caption{
    Bayesian reproduction of the high-$m$ validation in the SKA2 spectroscopic-redshift reference configuration. The left panel compares the SKA2
    spectroscopic auto-correlation, the \ofour auto-correlation, the radio--optical cross-correlation, and the full multi-tracer combination. Solid
    contours show the reference runs without injected bias, dashed contours the runs in which the injected bias is not modelled; the right panel shows
    the self-calibrated runs in the $(\Omega_c,S_8)$ plane. The deliberately large order-$0.1$ injection is used only as an inflated-bias test, making
    the calibration-induced displacement visually clear and verifying that the nuisance-parameter model can recover the fiducial cosmology.
    }
    \label{fig:preliminary_high_m}
\end{figure}

This section follows the hierarchy introduced above. We first verify, with a Bayesian sampling analysis, the qualitative behaviour predicted in
\PaperIII: an unmodelled multiplicative shear calibration bias displaces the posterior in the $(\Omega_c,S_8)$ plane, while introducing calibration
nuisance parameters and using radio--optical cross-information recentres the constraints.

We then use the SKA2 spectroscopic-redshift configuration as a deliberately clean trial case: it is optimistic in redshift information, but
pessimistic in the injected multiplicative-bias amplitude. Finally, after motivating the move to the asymmetric calibration assumption, we present the
multi-tracer forecasts for the different SKA redshift-distribution assumptions described in \cref{sec:survey_configurations}.

For the plots we use
\begin{equation}
S_8=\sigma_8\sqrt{\frac{\Omega_m}{0.3}},
\qquad
\Omega_m=\Omega_c+\Omega_b,
\label{eq:s8_definition}
\end{equation}
which better follows the main weak-lensing degeneracy direction than $\sigma_8$ alone, since the cosmic-shear signal depends primarily on a
combination of the amplitude of matter fluctuations and $\Omega_m$
\cite{1997A&A...322....1B,1997ApJ...484..560J}.

\subsection{Bayesian reproduction of the high-\texorpdfstring{$m$}{m} validation}\label{sec:preliminary_high_m}

As a first validation, we reproduce the \PaperIII multiplicative-bias test with Bayesian \textit{emcee} chains. The purpose of this run is not to
define a realistic survey requirement, but to check that the likelihood and nuisance-parameter model respond to a large injected calibration error in
the expected way. We therefore intentionally adopt unrealistically large values of the multiplicative bias, \(O(10^{-1})\), for our calibration-bias
assumption.

The result is shown in \cref{fig:preliminary_high_m}. The left panel shows the full validation set, while the right panel isolates the self-calibrated
contours. When the calibration bias is injected in the data but not included in the model, the posterior in the $(\Omega_c,S_8)$ plane is shifted with
respect to the fiducial cosmology. Once the multiplicative-bias parameters are included and marginalised over, the posterior is recentred. The
recovery is visible for the auto-correlation cases, but the radio--optical cross-correlation and the full multi-tracer combination are the
configurations that directly exploit the independence of the radio and optical calibration errors. This reproduces the main qualitative result of
\PaperIII in a sampling-based framework: the cross-experiment information can trade calibration uncertainty for additional nuisance directions without
producing a biased cosmological posterior.

\subsection{Full-cosmology SKA2 spectroscopic trial}\label{sec:ska2_highm_fullcosmo}

After validating the mechanism in the two-parameter projection, we extend the test to the full cosmological parameter set. The SKA2
spectroscopic-redshift case is useful at this stage because it removes photometric-redshift leakage from the radio side and therefore provides a clean
diagnostic of the multiplicative-bias model. We use it as a trial case and as a bridge to the previous SKA weak-lensing forecasts, not as the central
forecast of this paper.

\begin{figure}[tbp]
    \centering
    \includegraphics[width=0.85\textwidth]{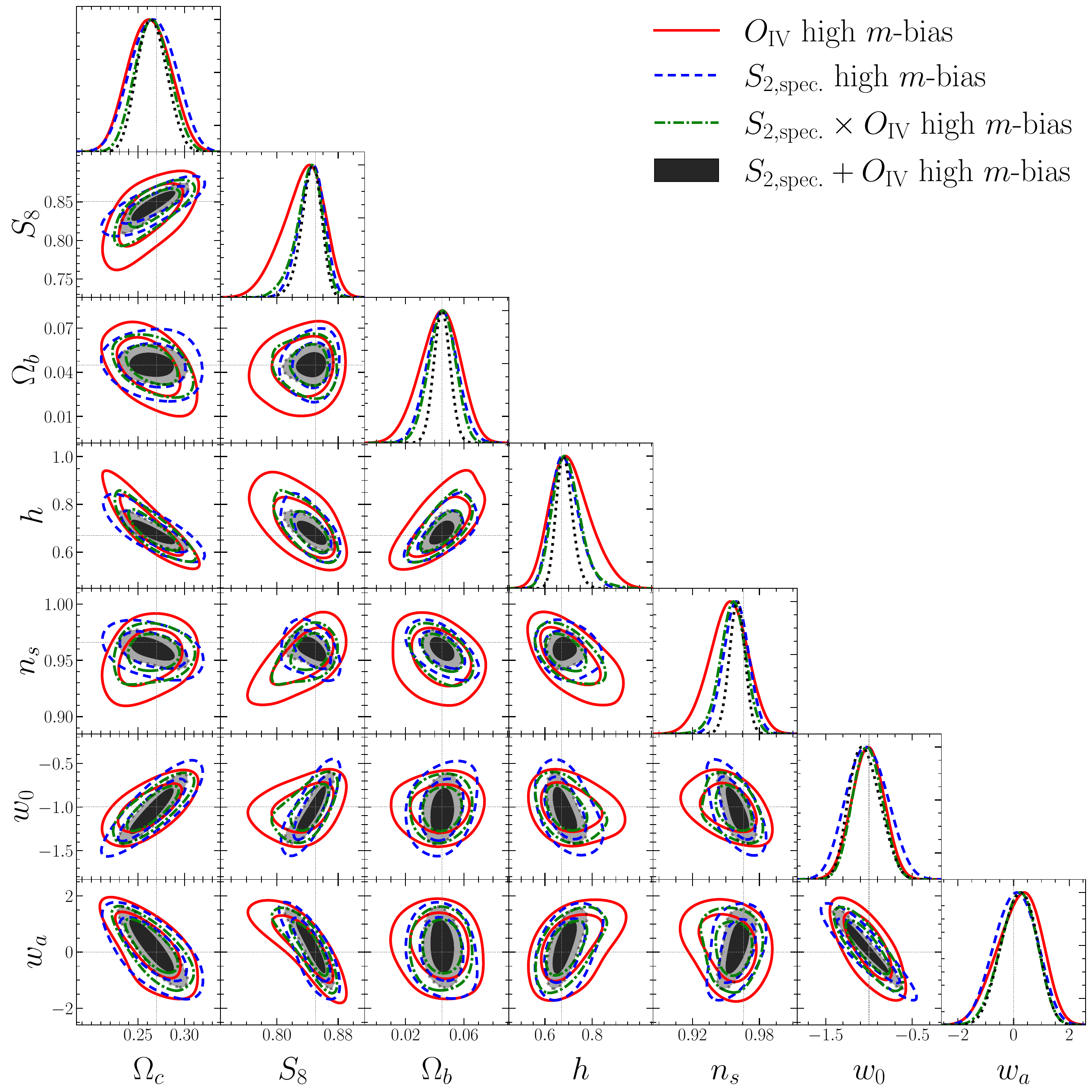}
    \caption{Full-cosmology high-$m$ trial for the SKA2 spectroscopic-redshift reference configuration. This is the optimistic radio-redshift and
    pessimistic calibration-bias case used to connect the preliminary validation to the full multi-parameter forecasts.}
    \label{fig:ska2_spec_highm_fullcosmo}
\end{figure}

\Cref{fig:ska2_spec_highm_fullcosmo} shows the corresponding full-cosmology high-$m$ contours. The main point is that the multi-tracer posterior
remains centred close to the fiducial point after self-calibration, while the individual auto-correlation cases carry the expected calibration
degeneracies. This motivates keeping the SKA2 spectroscopic case as a controlled reference when we later compare high- and low-$m$ assumptions.

\subsection{From the high-\texorpdfstring{$m$}{m} inflated-bias scenario to realistic calibration assumptions}\label{sec:mbias_transition}

The $10\%$ calibration-bias amplitude is intentionally much larger than the residual shear-calibration level targeted by Stage-IV weak-lensing
analyses. \emph{Euclid} image-simulation studies have shown that unmodelled faint or blended galaxies can generate multiplicative shear biases at the
level of a few $10^{-3}$, rising to order $10^{-2}$ when faint-galaxy clustering is included, and that the \emph{Euclid} shear-calibration budget
requires residual control at the few $10^{-3}$ level or better \cite{2019A&A...627A..59E}. More recent \emph{Euclid} shear-calibration work based on
LensMC finds measurement biases close to the \emph{Euclid} requirement once model bias is suppressed, with remaining contributions largely associated
with undetected faint galaxies \cite{EuclidLensMC2024}. Similarly, simulation-efficiency studies for \emph{Euclid} shear-bias calibration emphasise
the need to reduce residual calibration uncertainties with large and accurate image simulations \cite{Jansen2024ShearCal}. These results motivate
treating order-$0.1$ as an inflated-bias test and using an order-$10^{-3}$ optical residual-bias assumption in the baseline forecasts.

\begin{figure}[tbp]
    \centering
    \includegraphics[width=0.85\textwidth]{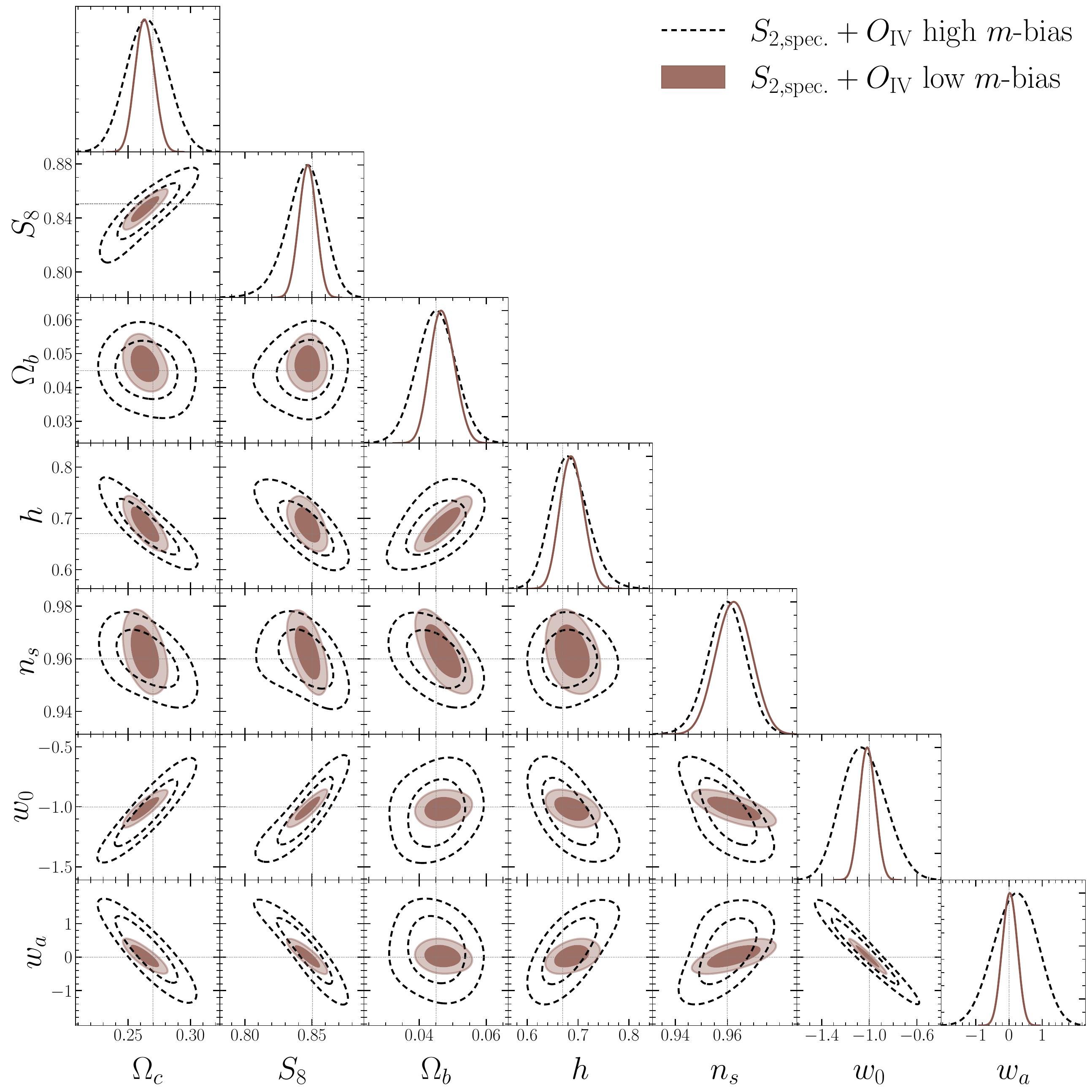}
    \caption{Transition from the pessimistic high-$m$ validation to the realistic low-$m$ forecast in the SKA2 spectroscopic-redshift configuration.
    Both contours use the same $n(z)$ and the same multi-tracer data vector; only the forecast calibration assumption is changed, tightening the
    optical residual-bias range while leaving the SKA nuisance range conservative.}
    \label{fig:phase2_mbias_transition}
\end{figure}

We isolate this transition in \cref{fig:phase2_mbias_transition}, where the survey and redshift-distribution assumptions are kept fixed to the SKA2
spectroscopic case and only the forecast calibration assumption is changed, tightening the optical residual-bias range while leaving the SKA nuisance
range conservative. The high-$m$ posterior is broader because the likelihood must marginalise over a much larger optical calibration volume. The
low-$m$ posterior gives the reference precision expected once external optical shear-calibration information has reduced the allowed residual bias,
while the radio calibration range remains intentionally broad. This comparison is the point at which the analysis moves from validation to the
realistic SKA1/SKA2 forecasts.

\subsection{Realistic low-\texorpdfstring{$m$}{m} multi-tracer forecasts}\label{sec:realistic_lowm_forecasts}

The baseline forecasts use the radio redshift distributions shown in \cref{fig:nz_distributions} together with the asymmetric calibration assumption.
In these runs, ``low-$m$'' is a compact label for the optical Stage-IV component: the \ofour{} residual calibration is assumed to be of order $|m_{\rm
OIV}|\sim10^{-3}$, while the SKA multiplicative-bias nuisance parameters remain assigned a conservative order-$0.1$ range. These runs compare the
mixed SKA1 Medium-Deep case, the corresponding SKA1 spectroscopic-redshift limit, the SKA2 large-area mixed case, and the SKA2 spectroscopic-redshift
limit. This ordering connects the forecast directly to the source distributions: the SKA1 mixed case is the realistic Phase-1 configuration, while the
SKA2 cases show how the result evolves as the radio area, source density, and redshift information improve.

For these low-$m$ baseline runs we use \textit{nautilus} rather than \textit{emcee}, for computational efficiency. The reason is practical: the full
multi-tracer likelihood contains the cosmological parameters plus one multiplicative-bias nuisance parameter per tomographic bin and survey, and the
repeated evaluation of all auto- and cross-spectra becomes expensive. We verify the sampler change by rerunning the SKA2 spectroscopic configuration
with both samplers. The shifts in posterior means and marginalised widths are below the percent level, well below the relative gains discussed here.
We therefore interpret the differences among the SKA1/SKA2, photometric/spectroscopic, and cross/multi-tracer configurations as survey-information
effects rather than sampler artefacts.

\begin{figure}[tbp]
    \centering
    \includegraphics[width=0.85\textwidth]{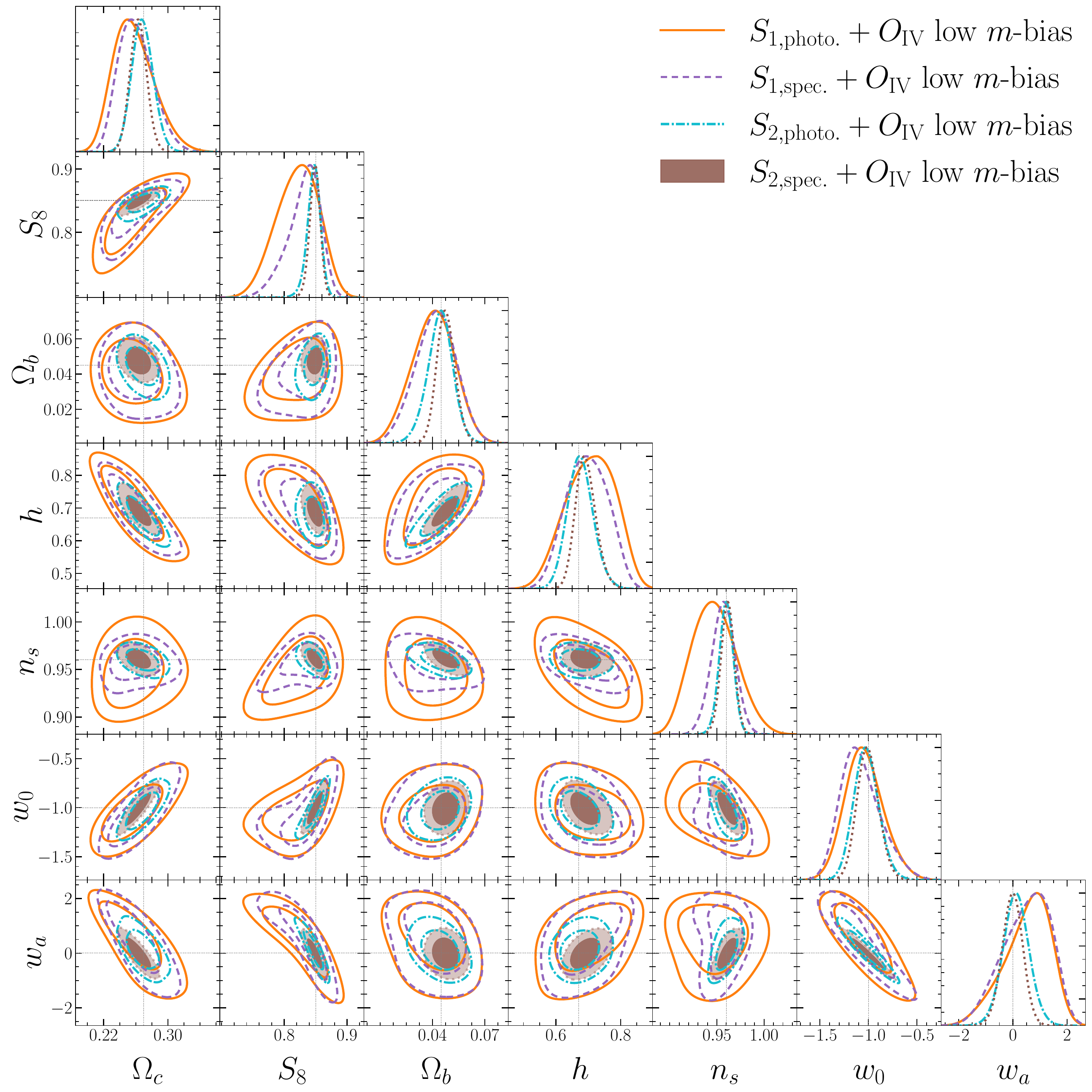}
    \caption{Low-$m$ multi-tracer forecasts for the four SKA redshift-information cases: $S_{1,{\rm photo.}}+O_{\rm IV}$, $S_{1,{\rm spec.}}+O_{\rm
    IV}$, $S_{2,{\rm photo.}}+O_{\rm IV}$, and $S_{2,{\rm spec.}}+O_{\rm IV}$. The plotted parameter is $S_8$ rather than $\sigma_8$, following
    \cref{eq:s8_definition}. The label ``low-$m$'' denotes the optical calibration assumption only; the SKA calibration nuisance range remains
    conservative in these forecasts.}
    \label{fig:triangle_four_runs}
\end{figure}

The resulting low-$m$ constraints are shown in \cref{fig:triangle_four_runs}. The SKA1 mixed case is broader, as expected from its smaller area and
lower radio source density, but it still tracks the same degeneracy structure as the higher-statistics configurations. The SKA1 spectroscopic case
shows the gain obtainable if the radio redshift information improves. The SKA2 large-area mixed and SKA2 spectroscopic cases provide the far-future
comparison: they are not the main Phase-1 claim, but they show that the same self-calibration mechanism scales to a deeper and wider radio survey.

\subsection{Summary across configurations}\label{sec:summary_tension}

\begin{figure}[tbp]
    \centering
    \includegraphics[width=0.96\textwidth]{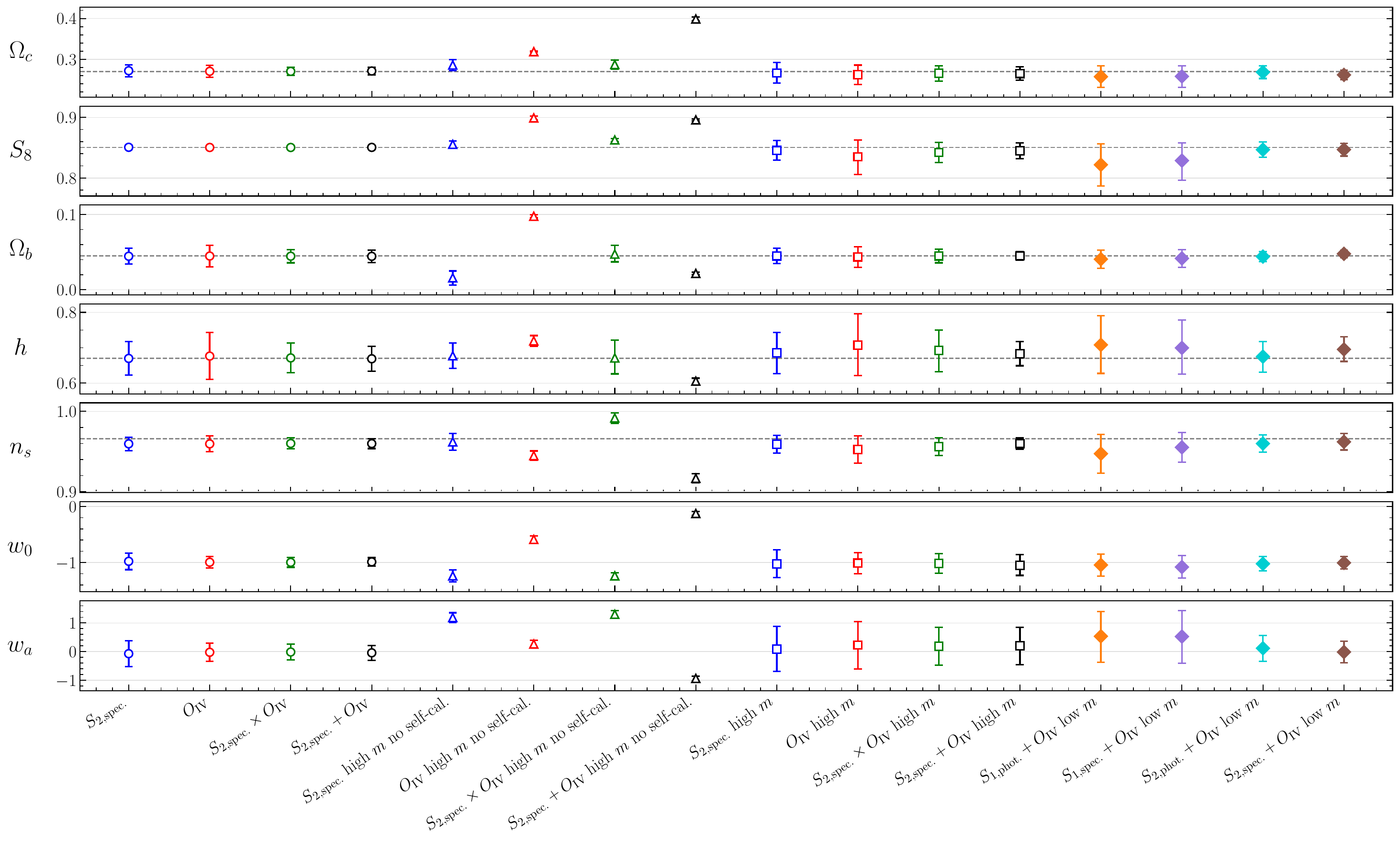}
    \caption{Tension-like summary of the marginalised cosmological constraints
    across the validation and realistic forecast configurations. The horizontal reference line in each panel marks the fiducial value. The figure
    separates the deliberately pessimistic high-$m$ inflated-bias runs from the low-$m$ SKA1/SKA2 multi-tracer forecasts; here low-$m$ refers to the
    optical component of the asymmetric calibration assumption.}
    \label{fig:summary_tension_all}
\end{figure}

\Cref{fig:summary_tension_all} summarises the same posterior information in a compact tension-like format. This view is useful because the central
question of this paper is not only whether a given configuration is statistically tight, but whether it remains centred on the fiducial cosmology once
multiplicative calibration uncertainties are included. The high-$m$ cases without self-calibration illustrate the failure mode: some of these
posteriors can look apparently precise in one-dimensional projections, but they are displaced from the fiducial point. They are therefore shown as a
diagnostic of calibration bias, not as viable forecasts. The high-$m$ self-calibrated cases demonstrate that the nuisance-parameter model recentres
the posterior, while the low-$m$ SKA1/SKA2 points show the realistic hierarchy once the optical residual calibration assumption is tightened while the
radio calibration range is kept broad.

To quantify the trends visible in the posterior contours we use both marginal and contour-level gain metrics. For a single parameter, the marginal
precision gain is
\begin{equation}
G_p({\cal C}|{\cal B})
=100\left[1-
\frac{\sigma_p({\cal C})}{\sigma_p({\cal B})}
\right],
\label{eq:gain_metric}
\end{equation}
where ${\cal C}$ is the configuration being tested and ${\cal B}$ is the baseline specified in each table. Because the most visible improvement in a
triangle plot is often a rotation or compression of a degeneracy rather than a smaller one-dimensional width, we also quote two contour-level gains,
\begin{align}
G^A_{\Omega_c,S_8}
&=100\left[1-
\frac{A_{\Omega_c,S_8}({\cal C})}
     {A_{\Omega_c,S_8}({\cal B})}
\right],\\
G^V_{\rm cosmo}
&=100\left[1-
\frac{V_{\rm cosmo}({\cal C})}
     {V_{\rm cosmo}({\cal B})}
\right],
\label{eq:area_volume_gain_metric}
\end{align}
where $A_{\Omega_c,S_8}=\sqrt{\det {\bf C}_{\Omega_c,S_8}}$ and $V_{\rm cosmo}=\sqrt{\det {\bf C}_{\rm cosmo}}$. These are not independent figures of
merit, but they provide a compact numerical description of the contour shrinkage seen in the figures. We note that the seven-dimensional volume gain
is the more prior-sensitive of the two: in the SKA1 configurations the marginalised widths of $\sigma_8$, $w_0$ and $w_a$ are a non-negligible
fraction of their sampling ranges, so part of the quoted volume reduction reflects the baseline approaching the prior boundary rather than a purely
data-driven improvement. The $(\Omega_c,S_8)$ area gain is not affected by this and is the more robust indicator. All gains are quoted to two
significant figures, consistent with the sampler-level reproducibility established in \cref{app:sampler}.

The most direct visual comparison is relative to the \ofour auto-correlation, and is reported in \cref{tab:gain_vs_oiv_auto}. The baseline is always
matched to the calibration regime of the configuration being tested: reference rows are compared to the reference \ofour auto-correlation, high-$m$
no-calibration rows to the high-$m$ \ofour no-calibration auto-correlation, and high-$m$ self-calibrated rows to the corresponding high-$m$ \ofour
self-calibrated auto-correlation. In the reference SKA2 spectroscopic validation, adding the radio--optical cross-correlation reduces the
$(\Omega_c,S_8)$ area by $46$ per cent relative to \ofour alone, while the full multi-tracer combination reaches $58$ per cent. The same comparison
gives seven-dimensional volume gains of $93$ and $94$ per cent, respectively. In the high-$m$ self-calibrated inflated-bias case, the multi-tracer
combination gives a $78$ per cent area gain and a $99.4$ per cent volume gain relative to the \ofour self-calibrated auto-correlation. The high-$m$
no-calibration rows are reported for completeness only. In this regime the gain metric loses its usual interpretation, because the reference posterior
is itself biased and artificially tight: the negative entries reflect the spurious precision of the uncalibrated \ofour baseline rather than a
degradation of the cross-correlation. Together with the shifted posterior means in \cref{tab:posterior_values_all_cosmo}, they quantify the scale of
the bias incurred when calibration is not modelled.

\begin{table}[tbp]
    \centering
    \scriptsize
    \setlength{\tabcolsep}{2.0pt}
    \renewcommand{\arraystretch}{1.12}
    \caption{
Precision gains relative to the \ofour auto-correlation baseline. For each configuration ${\cal C}$ we quote the gain with respect to the \ofour
baseline in the same calibration regime, explicitly indicated in the ${\cal B}$ column. The fourth and fifth columns report the reduction of the
$(\Omega_c,S_8)$ posterior area and of the seven-dimensional cosmological posterior volume; the remaining columns give the one-dimensional marginal
gains. This table provides the most direct numerical counterpart to the visual comparison with the \ofour contours in the triangle plots. All entries
are in per cent.
}
    \label{tab:gain_vs_oiv_auto}
    \begin{tabular*}{\textwidth}{@{\extracolsep{\fill}}lllrrrrrrrrr@{}}
    \hline
    Regime
    & ${\cal C}$
    & ${\cal B}$
    & $G^A_{\Omega_c,S_8}$
    & $G^V_{\rm cosmo}$
    & $G_{\Omega_c}$
    & $G_{S_8}$
    & $G_{\Omega_b}$
    & $G_h$
    & $G_{n_s}$
    & $G_{w_0}$
    & $G_{w_a}$
    \\
    \hline
    reference & $S_{2,\rm spec.}\times O_{\rm IV}$ & $O_{\rm IV}$ & 46 & 93 & 32 & 14 & 38 & 37 & 29 & 14 & 16 \\
    reference & $S_{2,\rm spec.}+O_{\rm IV}$ & $O_{\rm IV}$ & 58 & 94 & 36 & 37 & 41 & 47 & 37 & 26 & 20 \\
    high-$m$, no cal. & $S_{2,\rm spec.}\times O_{\rm IV}$ & $O_{\rm IV}$ no cal. & $-528$ & $-613$ & $-758$ & 19 & $-367$ & $-190$ & $-12$ & 4 &
    $-0.5$ \\
    high-$m$, no cal. & $S_{2,\rm spec.}+O_{\rm IV}$ & $O_{\rm IV}$ no cal. & $-117$ & 73 & $-295$ & 43 & 17 & 45 & 2 & 43 & 39 \\
    high-$m$, self-cal. & $S_{2,\rm spec.}\times O_{\rm IV}$ & $O_{\rm IV}$ self-cal. & 53 & 90 & 18 & 36 & 33 & 29 & 33 & 8 & 19 \\
    high-$m$, self-cal. & $S_{2,\rm spec.}+O_{\rm IV}$ & $O_{\rm IV}$ self-cal. & 78 & 99.4 & 30 & 51 & 59 & 60 & 59 & 4 & 21 \\
    \hline
    \end{tabular*}
\end{table}

As a conservative cross-check, \cref{tab:gain_vs_best_auto} repeats the same calculation relative to the best individual auto-correlation in each
regime. This removes the possibility that the gain is driven only by comparing to the weaker of the two single-survey constraints. The qualitative
result is unchanged: the reference multi-tracer configuration improves the $(\Omega_c,S_8)$ area by $58$ per cent and the full cosmological volume by
$91$ per cent relative to the best auto-correlation, while the high-$m$ self-calibrated multi-tracer case gives corresponding gains of $57$ and $98$
per cent. Some one-dimensional gains remain negative, especially for parameters aligned with residual degeneracy directions. This is expected and is
the reason why the area and volume gains are quoted alongside the marginal ones.

\begin{table}[tbp]
    \centering
    \scriptsize
    \setlength{\tabcolsep}{2.0pt}
    \renewcommand{\arraystretch}{1.12}
    \caption{
Conservative gains relative to the best individual auto-correlation baseline. For each parameter, area, or volume metric, ${\cal B}$ is the tighter of
the SKA2 spectroscopic and \ofour auto-correlation constraints in the same calibration regime, as indicated in the ${\cal B}$ column. A positive entry
therefore means that the cross-only or multi-tracer configuration improves over the best single-survey auto-correlation. All entries are in per cent.
}
    \label{tab:gain_vs_best_auto}
    \begin{tabular*}{\textwidth}{@{\extracolsep{\fill}}lllrrrrrrrrr@{}}
    \hline
    Regime
    & ${\cal C}$
    & ${\cal B}$
    & $G^A_{\Omega_c,S_8}$
    & $G^V_{\rm cosmo}$
    & $G_{\Omega_c}$
    & $G_{S_8}$
    & $G_{\Omega_b}$
    & $G_h$
    & $G_{n_s}$
    & $G_{w_0}$
    & $G_{w_a}$
    \\
    \hline
    reference & $S_{2,\rm spec.}\times O_{\rm IV}$ & best auto & 46 & 89 & 32 & 14 & 16 & 12 & 17 & 14 & 16 \\
    reference & $S_{2,\rm spec.}+O_{\rm IV}$ & best auto & 58 & 91 & 36 & 37 & 21 & 26 & 26 & 26 & 20 \\
    high-$m$, no cal. & $S_{2,\rm spec.}\times O_{\rm IV}$ & best auto, no cal. & $-528$ & $-613$ & $-758$ & 19 & $-367$ & $-190$ & $-12$ & 4 & $-0.5$
    \\
    high-$m$, no cal. & $S_{2,\rm spec.}+O_{\rm IV}$ & best auto, no cal. & $-117$ & 73 & $-295$ & 43 & 17 & 45 & 2 & 43 & 39 \\
    high-$m$, self-cal. & $S_{2,\rm spec.}\times O_{\rm IV}$ & best auto, self-cal. & 9 & 64 & 18 & $-7$ & 12 & $-4$ & $-3$ & 8 & 15 \\
    high-$m$, self-cal. & $S_{2,\rm spec.}+O_{\rm IV}$ & best auto, self-cal. & 57 & 98 & 30 & 18 & 46 & 41 & 37 & 4 & 17 \\
    \hline
    \end{tabular*}
\end{table}

The low-$m$ baseline forecasts are summarised in \cref{tab:lowm_transition_gain}. For SKA1, replacing the mixed photo--spectroscopic radio redshift
distribution by the spectroscopic limit gives a modest area gain of $16$ per cent and a volume gain of $35$ per cent. The dominant improvement is the
move from SKA1 to SKA2: at fixed mixed redshift information the area and volume gains are $75$ and $99.0$ per cent, respectively. In the spectroscopic
limit the SKA2 multi-tracer configuration improves over the SKA1 spectroscopic case by $85$ per cent in the $(\Omega_c,S_8)$ area and by $99.8$ per
cent in the seven-dimensional volume. The overall low-$m$ improvement from the realistic SKA1 mixed case to the SKA2 spectroscopic limit is $88$ per
cent in area and $99.9$ per cent in volume. These numbers support the visual hierarchy in \cref{fig:triangle_four_runs}: SKA1 already provides useful
independent calibration information, while SKA2 turns the same mechanism into a much stronger far-future constraint.

\begin{table}[tbp]
    \centering
    \scriptsize
    \setlength{\tabcolsep}{1.2pt}
    \renewcommand{\arraystretch}{1.12}
    \caption{
Relative gains between the low-$m$ radio--optical multi-tracer configurations. The shorthand low-$m$ refers to the optical \ofour{} calibration
assumption; the SKA calibration nuisance range is kept broad in all rows. The comparisons isolate the effect of improving the SKA redshift
information, moving from SKA1 to SKA2, and combining both improvements. The area and volume gains summarise the reduction of the posterior contours,
while the remaining columns give one-dimensional marginal gains. All entries are in per cent.
}
    \label{tab:lowm_transition_gain}
    \begin{tabular*}{\textwidth}{@{\extracolsep{\fill}}llllrrrrrrrrr@{}}
    \hline
    Case
    & Step
    & ${\cal C}$
    & ${\cal B}$
    & $G^A_{\Omega_c,S_8}$
    & $G^V_{\rm cosmo}$
    & $G_{\Omega_c}$
    & $G_{S_8}$
    & $G_{\Omega_b}$
    & $G_h$
    & $G_{n_s}$
    & $G_{w_0}$
    & $G_{w_a}$
    \\
    \hline
    L1 & redshift information, SKA1 & $S_{1,\rm spec.}+O_{\rm IV}$ & $S_{1,\rm photo.}+O_{\rm IV}$ & 16 & 35 & $-0.5$ & 8 & 5 & 5 & 20 & $-3$ & $-0.9$
    \\
    L2 & phase upgrade, photo-$z$ & $S_{2,\rm photo.}+O_{\rm IV}$ & $S_{1,\rm photo.}+O_{\rm IV}$ & 75 & 99.0 & 37 & 59 & 40 & 40 & 52 & 35 & 44 \\
    L3 & phase upgrade, spec-$z$ & $S_{2,\rm spec.}+O_{\rm IV}$ & $S_{1,\rm spec.}+O_{\rm IV}$ & 85 & 99.8 & 51 & 64 & 55 & 50 & 43 & 45 & 56 \\
    L4 & redshift information, SKA2 & $S_{2,\rm spec.}+O_{\rm IV}$ & $S_{2,\rm photo.}+O_{\rm IV}$ & 51 & 89 & 22 & 19 & 28 & 21 & 5 & 14 & 21 \\
    L5 & overall low-$m$ improvement & $S_{2,\rm spec.}+O_{\rm IV}$ & $S_{1,\rm photo.}+O_{\rm IV}$ & 88 & 99.9 & 51 & 67 & 57 & 53 & 54 & 44 & 56 \\
    \hline
    \end{tabular*}
\end{table}

For completeness, \cref{tab:posterior_values_all_cosmo} reports the posterior means and asymmetric $68$ per cent intervals used to construct
\cref{fig:summary_tension_all}. These values make explicit the difference between precision and accuracy in the high-$m$ validation. For example, the
no-calibration \ofour run is tightly constrained but shifted to $(\Omega_c,S_8)=(0.319,0.899)$, while the high-$m$ self-calibrated multi-tracer run
returns $(0.265,0.845)$ with broader but recentred uncertainties. In the low-$m$ set, the SKA2 mixed and spectroscopic multi-tracer cases lie close to
the fiducial values and have substantially smaller uncertainties than the SKA1 mixed case.

\begin{table}[tbp]
    \centering
    \scriptsize
    \setlength{\tabcolsep}{2.5pt}
    \renewcommand{\arraystretch}{1.15}
    \caption{
    Posterior means and asymmetric 68 per cent marginal intervals for the cosmological parameters in the validation and forecast configurations. The
    values are computed from the same posterior samples used in the tension-like summary plot and are reported with parameter-appropriate numerical
    precision. The quoted $S_8$ values follow \cref{eq:s8_definition} with $\Omega_m=\Omega_c+\Omega_b$. Runs R5--R8 use the widened cosmological
    sampling ranges of \cref{tab:priors_revised}.
    }
    \label{tab:posterior_values_all_cosmo}
    \begin{tabular*}{\textwidth}{@{\extracolsep{\fill}}llrrrr@{}}
    \hline
    Run
    & Configuration
    & $\Omega_c$
    & $S_8$
    & $\Omega_b$
    & $h$
    \\
    \hline
    R1 & $S_{2,\rm spec.}$ & $0.272^{+0.015}_{-0.015}$ & $0.851^{+0.004}_{-0.004}$ & $0.0446^{+0.0105}_{-0.0105}$ & $0.670^{+0.047}_{-0.047}$ \\
    R2 & $O_{\rm IV}$ & $0.271^{+0.015}_{-0.015}$ & $0.850^{+0.003}_{-0.003}$ & $0.0448^{+0.0142}_{-0.0142}$ & $0.676^{+0.066}_{-0.066}$ \\
    R3 & $S_{2,\rm spec.}\times O_{\rm IV}$ & $0.270^{+0.010}_{-0.010}$ & $0.850^{+0.003}_{-0.003}$ & $0.0446^{+0.0088}_{-0.0088}$ &
    $0.671^{+0.042}_{-0.041}$ \\
    R4 & $S_{2,\rm spec.}+O_{\rm IV}$ & $0.271^{+0.010}_{-0.009}$ & $0.851^{+0.002}_{-0.002}$ & $0.0445^{+0.0083}_{-0.0083}$ &
    $0.669^{+0.035}_{-0.035}$ \\
    R5 & $S_{2,\rm spec.}$ high $m$, no cal. & $0.286^{+0.013}_{-0.013}$ & $0.856^{+0.005}_{-0.005}$ & $0.0159^{+0.0092}_{-0.0096}$ &
    $0.677^{+0.036}_{-0.036}$ \\
    R6 & $O_{\rm IV}$ high $m$, no cal. & $0.319^{+0.001}_{-0.001}$ & $0.899^{+0.003}_{-0.003}$ & $0.0976^{+0.0019}_{-0.0020}$ &
    $0.719^{+0.015}_{-0.015}$ \\
    R7 & $S_{2,\rm spec.}\times O_{\rm IV}$ high $m$, no cal. & $0.287^{+0.011}_{-0.012}$ & $0.863^{+0.002}_{-0.002}$ & $0.0474^{+0.0117}_{-0.0103}$ &
    $0.671^{+0.051}_{-0.045}$ \\
    R8 & $S_{2,\rm spec.}+O_{\rm IV}$ high $m$, no cal. & $0.399^{+0.005}_{-0.005}$ & $0.896^{+0.002}_{-0.002}$ & $0.0218^{+0.0015}_{-0.0015}$ &
    $0.606^{+0.008}_{-0.008}$ \\
    R9 & $S_{2,\rm spec.}$ high $m$ & $0.266^{+0.026}_{-0.025}$ & $0.845^{+0.016}_{-0.016}$ & $0.0450^{+0.0102}_{-0.0102}$ & $0.686^{+0.058}_{-0.059}$
    \\
    R10 & $O_{\rm IV}$ high $m$ & $0.262^{+0.024}_{-0.024}$ & $0.835^{+0.027}_{-0.029}$ & $0.0437^{+0.0135}_{-0.0136}$ & $0.707^{+0.089}_{-0.086}$ \\
    R11 & $S_{2,\rm spec.}\times O_{\rm IV}$ high $m$ & $0.266^{+0.019}_{-0.019}$ & $0.842^{+0.017}_{-0.017}$ & $0.0450^{+0.0091}_{-0.0091}$ &
    $0.692^{+0.058}_{-0.060}$ \\
    R12 & $S_{2,\rm spec.}+O_{\rm IV}$ high $m$ & $0.265^{+0.016}_{-0.016}$ & $0.845^{+0.013}_{-0.013}$ & $0.0450^{+0.0055}_{-0.0055}$ &
    $0.683^{+0.034}_{-0.034}$ \\
    R13 & $S_{1,\rm photo.}+O_{\rm IV}$ low $m$ & $0.257^{+0.026}_{-0.026}$ & $0.822^{+0.034}_{-0.035}$ & $0.0407^{+0.0121}_{-0.0124}$ &
    $0.708^{+0.082}_{-0.081}$ \\
    R14 & $S_{1,\rm spec.}+O_{\rm IV}$ low $m$ & $0.258^{+0.026}_{-0.026}$ & $0.829^{+0.029}_{-0.032}$ & $0.0418^{+0.0114}_{-0.0118}$ &
    $0.700^{+0.079}_{-0.075}$ \\
    R15 & $S_{2,\rm photo.}+O_{\rm IV}$ low $m$ & $0.268^{+0.016}_{-0.016}$ & $0.847^{+0.013}_{-0.012}$ & $0.0442^{+0.0068}_{-0.0070}$ &
    $0.675^{+0.043}_{-0.044}$ \\
    R16 & $S_{2,\rm spec.}+O_{\rm IV}$ low $m$ & $0.262^{+0.012}_{-0.012}$ & $0.847^{+0.011}_{-0.011}$ & $0.0478^{+0.0051}_{-0.0050}$ &
    $0.695^{+0.035}_{-0.034}$ \\
    \hline
    \end{tabular*}

    \vspace{0.6em}

    \begin{tabular*}{\textwidth}{@{\extracolsep{\fill}}llrrr@{}}
    \hline
    Run
    & Configuration
    & $n_s$
    & $w_0$
    & $w_a$
    \\
    \hline
    R1 & $S_{2,\rm spec.}$ & $0.960^{+0.008}_{-0.008}$ & $-0.98^{+0.15}_{-0.15}$ & $-0.07^{+0.45}_{-0.46}$ \\
    R2 & $O_{\rm IV}$ & $0.960^{+0.010}_{-0.010}$ & $-1.00^{+0.10}_{-0.10}$ & $-0.02^{+0.32}_{-0.32}$ \\
    R3 & $S_{2,\rm spec.}\times O_{\rm IV}$ & $0.960^{+0.007}_{-0.007}$ & $-1.00^{+0.09}_{-0.09}$ & $-0.02^{+0.27}_{-0.27}$ \\
    R4 & $S_{2,\rm spec.}+O_{\rm IV}$ & $0.960^{+0.006}_{-0.006}$ & $-0.99^{+0.07}_{-0.07}$ & $-0.04^{+0.26}_{-0.26}$ \\
    R5 & $S_{2,\rm spec.}$ high $m$, no cal. & $0.962^{+0.010}_{-0.010}$ & $-1.24^{+0.11}_{-0.11}$ & $1.19^{+0.17}_{-0.17}$ \\
    R6 & $O_{\rm IV}$ high $m$, no cal. & $0.945^{+0.006}_{-0.006}$ & $-0.59^{+0.06}_{-0.06}$ & $0.26^{+0.13}_{-0.13}$ \\
    R7 & $S_{2,\rm spec.}\times O_{\rm IV}$ high $m$, no cal. & $0.992^{+0.007}_{-0.007}$ & $-1.24^{+0.06}_{-0.06}$ & $1.30^{+0.13}_{-0.13}$ \\
    R8 & $S_{2,\rm spec.}+O_{\rm IV}$ high $m$, no cal. & $0.917^{+0.006}_{-0.006}$ & $-0.13^{+0.03}_{-0.03}$ & $-0.94^{+0.08}_{-0.08}$ \\
    R9 & $S_{2,\rm spec.}$ high $m$ & $0.959^{+0.011}_{-0.011}$ & $-1.02^{+0.25}_{-0.24}$ & $0.08^{+0.79}_{-0.78}$ \\
    R10 & $O_{\rm IV}$ high $m$ & $0.952^{+0.017}_{-0.017}$ & $-1.01^{+0.19}_{-0.19}$ & $0.23^{+0.82}_{-0.84}$ \\
    R11 & $S_{2,\rm spec.}\times O_{\rm IV}$ high $m$ & $0.956^{+0.011}_{-0.011}$ & $-1.02^{+0.17}_{-0.17}$ & $0.18^{+0.66}_{-0.65}$ \\
    R12 & $S_{2,\rm spec.}+O_{\rm IV}$ high $m$ & $0.960^{+0.007}_{-0.007}$ & $-1.05^{+0.19}_{-0.18}$ & $0.21^{+0.65}_{-0.66}$ \\
    R13 & $S_{1,\rm photo.}+O_{\rm IV}$ low $m$ & $0.947^{+0.024}_{-0.024}$ & $-1.04^{+0.20}_{-0.19}$ & $0.53^{+0.86}_{-0.91}$ \\
    R14 & $S_{1,\rm spec.}+O_{\rm IV}$ low $m$ & $0.955^{+0.018}_{-0.018}$ & $-1.08^{+0.21}_{-0.20}$ & $0.53^{+0.91}_{-0.93}$ \\
    R15 & $S_{2,\rm photo.}+O_{\rm IV}$ low $m$ & $0.960^{+0.011}_{-0.011}$ & $-1.02^{+0.13}_{-0.13}$ & $0.12^{+0.45}_{-0.46}$ \\
    R16 & $S_{2,\rm spec.}+O_{\rm IV}$ low $m$ & $0.962^{+0.010}_{-0.010}$ & $-1.01^{+0.11}_{-0.11}$ & $-0.02^{+0.37}_{-0.38}$ \\
    \hline
    \end{tabular*}
\end{table}

\section{Conclusions}\label{sec:conclusions}

The main science case of this work is the self-calibration of multiplicative shear systematics in a joint SKA Phase-1 and Stage-IV optical
weak-lensing analysis. The SKA2 spectroscopic case is included as a validation and far-future reference rather than as the baseline forecast.

Using \textit{emcee} chains, we first reproduce the qualitative behaviour of \PaperIII in a Bayesian framework. A large unmodelled multiplicative bias
displaces the posterior in the $(\Omega_c,S_8)$ plane, whereas introducing calibration nuisance parameters and combining radio and \ofour information
recentres the constraints. This deliberately pessimistic order-$0.1$ inflated-bias test is therefore useful for validating the likelihood and for
showing why apparently small marginal errors are not sufficient when the posterior is biased.

We then move to the asymmetric calibration assumption for the baseline forecasts: the \ofour{} residual multiplicative bias is taken to be of order
$10^{-3}$, while the SKA calibration nuisance range remains broad, of order $0.1$. The numerical gains quantify the behaviour visible in the triangle
plots. Relative to the \ofour auto-correlation, the reference SKA2 spectroscopic full multi-tracer case reduces the $(\Omega_c,S_8)$ area by $58$ per
cent, while the high-$m$ self-calibrated multi-tracer inflated-bias case achieves a $78$ per cent area reduction. When the comparison is made against
the best individual auto-correlation, the corresponding gains remain substantial, $58$ and $57$ per cent respectively. This confirms that the
improvement is not simply due to adding a second weak single-probe data set, but comes from the cross-experiment information and the different
calibration nuisance parameters.

For the realistic low-$m$ forecasts, where low-$m$ denotes the optical component only, the hierarchy among SKA configurations is clear. Improving the
redshift information within SKA1 gives only a modest contour-level gain, while moving from SKA1 to SKA2 produces a much larger improvement. The SKA2
spectroscopic multi-tracer configuration improves over the SKA1 spectroscopic case by $85$ per cent in the $(\Omega_c,S_8)$ area, and the overall
improvement from the SKA1 mixed configuration to the SKA2 spectroscopic limit is $88$ per cent in area. The corresponding seven-dimensional volume
gains are $99.8$ and $99.9$ per cent, but are more sensitive to the prior ranges and should be read alongside the area gains rather than on their own.
These numbers should be read as relative forecast gains at fixed modelling and calibration assumptions, rather than as final survey requirements.

The main conclusion is therefore consistent with the motivation of the SKA weak-lensing series: radio weak lensing is not only an independent
cosmological probe, but also a calibration resource for Stage-IV optical weak-lensing cosmology. Even in the SKA1 regime, where the radio
auto-correlation is not expected to dominate the cosmological constraining power, the radio--optical cross-correlation adds independent information on
shear-calibration systematics. SKA2 strengthens the same mechanism in the far-future limit, especially when spectroscopic-quality redshift information
is available. The combined picture is that multi-wavelength weak lensing provides a practical route to controlling multiplicative shear systematics
while retaining competitive dark-energy constraints.

% keep all main-text floats before the appendices
\FloatBarrier

\appendix

\section{Sampler and numerical robustness}\label{app:sampler}

The validation runs are performed with \textit{emcee}, following the structure of the original analysis. The asymmetric-calibration baseline runs are
performed with \textit{nautilus}, because the full multi-tracer likelihood is expensive once cosmology is combined with tomographic
multiplicative-bias nuisance parameters. The change of sampler is therefore motivated by computational cost. We verify the transition by running the
SKA2 spectroscopic-redshift multi-tracer configuration with both samplers. The resulting changes in posterior means and marginalised widths are below
the percent level for the cosmological parameters. These differences are much smaller than the relative gains between the survey configurations and
are therefore treated as sampling fluctuations rather than as a source of systematic uncertainty in the forecast. This reproducibility level also sets
the precision to which the gain metrics of \cref{sec:summary_tension} are quoted.

\FloatBarrier
\section{Binning and multipole-compression tests}\label{app:binning_tests}

For computational efficiency, some full-cosmology runs combine adjacent tomographic bins, reducing the ten-bin distributions shown in
\cref{fig:nz_distributions} to five effective bins. The purpose of the forecast is to compare relative gains among configurations at fixed
assumptions, not to optimise the absolute constraining power of a single final survey analysis. This compression therefore does not bias the central
question of the paper, provided that all configurations entering a given gain comparison are treated with the same binning and multipole sampling.

\begin{figure}[!htbp]
    \centering
    \subfloat[\ofour auto-correlation.]{
        \includegraphics[width=0.48\textwidth]{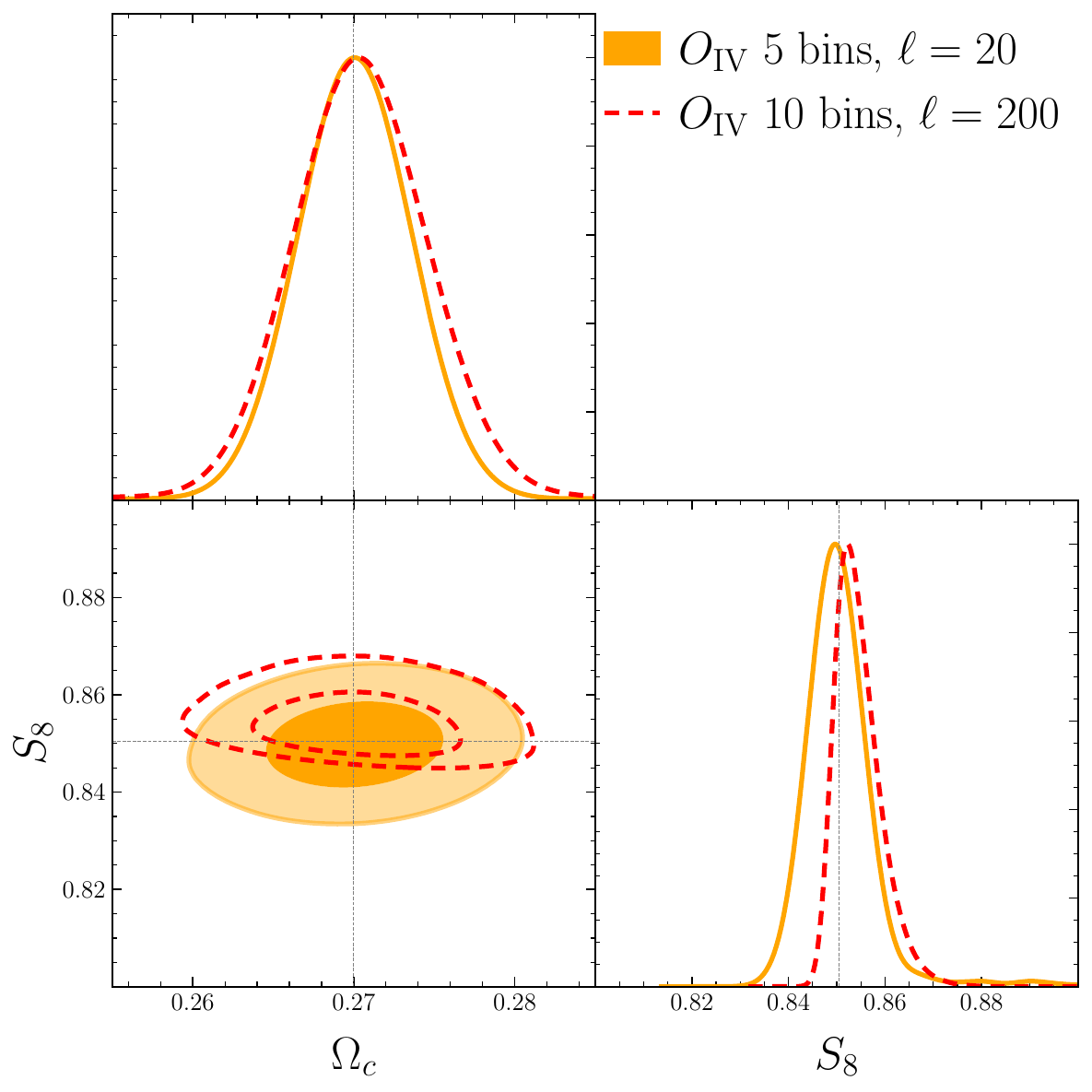}
    }
    \hfill
    \subfloat[SKA auto-correlation.]{
        \includegraphics[width=0.48\textwidth]{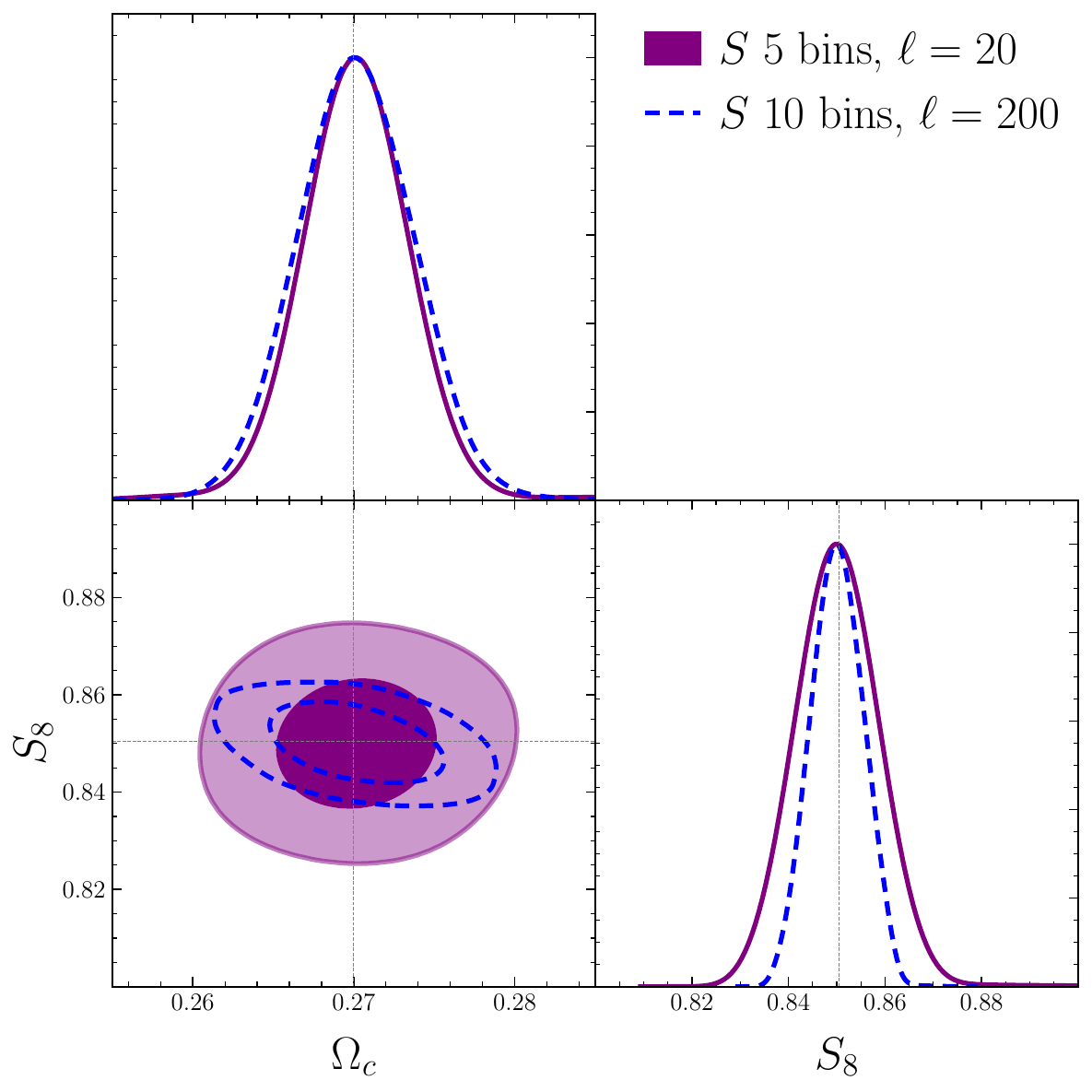}
    }

    \caption{
    Binning and multipole-compression tests for the auto-correlation validation runs. The left panel shows the \ofour auto-correlation case, while the
    right panel shows the corresponding SKA auto-correlation case. In both cases, reducing the data-vector size changes the absolute constraining
    power, as expected, but preserves the qualitative posterior structure relevant for the relative-gain analysis. This supports the use of reduced
    binning and multipole sampling in exploratory tests, provided that relative comparisons are performed between configurations with the same
    compression scheme.
    }
    \label{fig:binning_multipole_tests}
\end{figure}

\Cref{fig:binning_multipole_tests} shows the \ofour and radio auto-correlation checks used to validate this choice. Increasing the number of redshift
and multipole bins changes the absolute contour widths, as expected, but the location and orientation of the main weak-lensing degeneracy are stable.
We therefore use the reduced configuration as a controlled and computationally efficient approximation when exploring the full nuisance-parameter
space.

\FloatBarrier
\section{No-tomography SKA stress test}\label{app:no_tomography}

\begin{figure}[!htbp]
    \centering
    \includegraphics[width=0.6\textwidth]{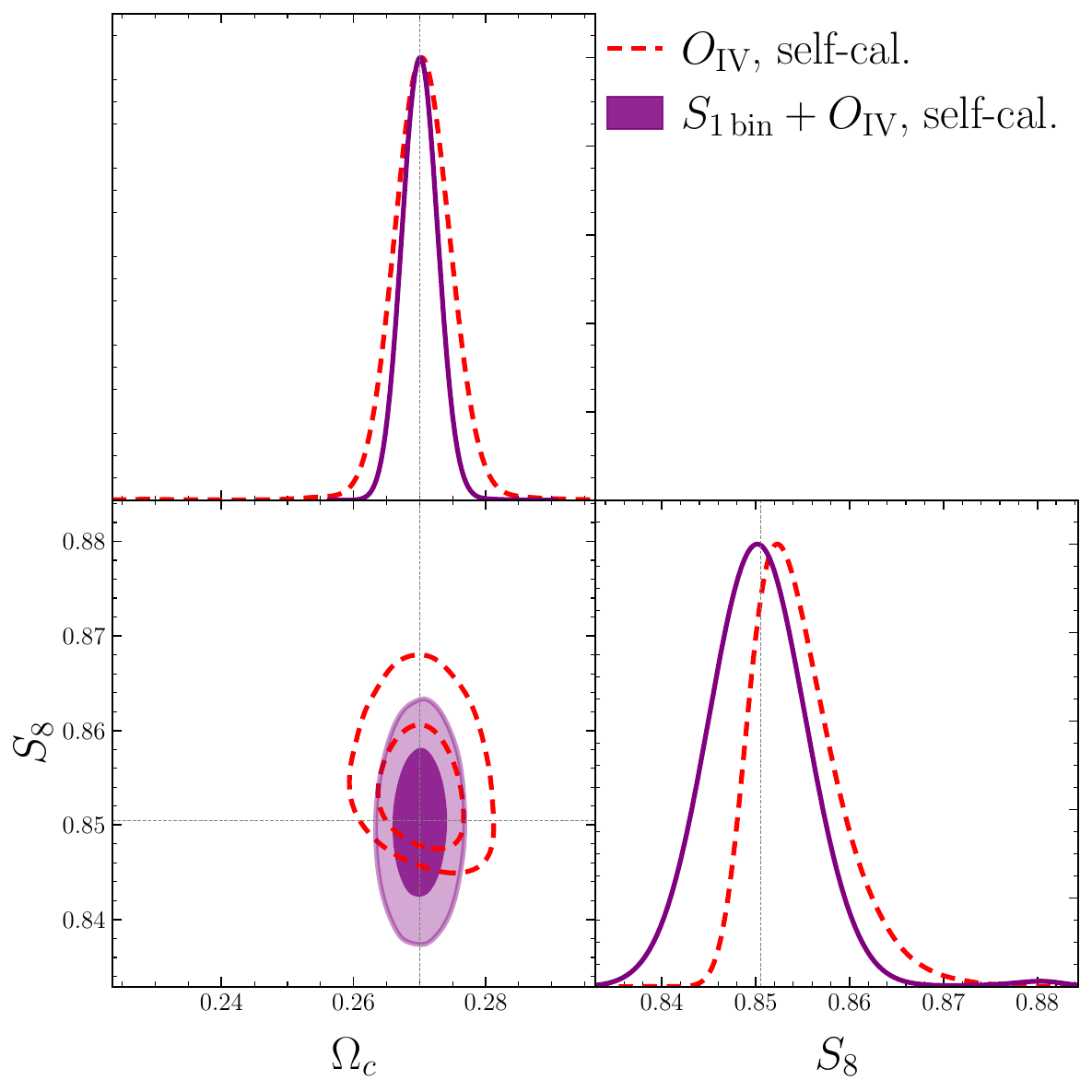}
    \caption{No-tomography SKA stress test. Collapsing the SKA source distribution to a single broad redshift bin strongly reduces the calibration and
    cosmological information available from the radio side, leading to only a small gain relative to the \ofour-only baseline.}
    \label{fig:single_bin_ska_test}
\end{figure}

We also test a deliberately pessimistic radio-redshift scenario in which the SKA side is collapsed to a single broad redshift bin while the \ofour
sample retains its tomographic information. This is a catastrophic-loss test for the radio redshift information. As shown in
\cref{fig:single_bin_ska_test}, the single-bin SKA data vector provides only a modest improvement over the \ofour-only case. This behaviour is
expected: without radio tomography, the cross-correlation still has some calibration leverage, but it cannot fully exploit the redshift dependence of
the lensing kernels. The result supports the main analysis choice of retaining tomographic information for the realistic SKA1 and SKA2 forecasts.

\FloatBarrier
\section{Fiducial parameters and nuisance ranges}
\label{app:priors}

This appendix summarises the fiducial cosmological model and the sampling ranges adopted in the Bayesian forecasts. The multiplicative-bias amplitudes
listed below should be interpreted as forecast assumptions rather than survey performance requirements. In the validation runs we use order-$0.1$
multiplicative amplitudes for both the radio and optical samples in order to test the self-calibration model in the pessimistic inflated-bias
scenario. In the baseline forecasts, instead, the term low-$m$ refers only to the optical \ofour{} component: the optical multiplicative-bias
amplitudes are assumed to be of order $10^{-3}$, while the SKA amplitudes are kept at the conservative order-$0.1$ level.

In the high-$m$ runs in which the injected calibration bias is deliberately not modelled (R5--R8 of \cref{tab:posterior_values_all_cosmo}), the
posterior is displaced from the fiducial point by construction. For these runs we therefore double the width of each cosmological sampling range about
its central value, so that the displaced posterior is not truncated by the prior boundary and the size of the calibration-induced bias can be measured
rather than merely bounded. Both the standard and the widened ranges are listed in \cref{tab:priors_revised}. Gain metrics are only ever computed
between configurations sharing the same sampling ranges.

\begin{table}[!htbp]
    \centering
    \small
    \setlength{\tabcolsep}{4pt}
    \caption{
    Fiducial cosmological values and sampling ranges used in the forecasts. The standard ranges apply to all runs except R5--R8, for which the width
    of each cosmological range is doubled about its central value so that the deliberately displaced posterior is not truncated by the prior boundary.
    The validation runs use order-$0.1$ multiplicative amplitudes for both surveys, while the baseline runs assume order-$10^{-3}$ amplitudes only for   \ofour{} and keep the SKA range conservative.
    }
    \label{tab:priors_revised}
    \begin{tabular}{@{}>{\raggedright\arraybackslash}p{0.20\textwidth}c>{\raggedright\arraybackslash}p{0.34\textwidth}l@{}}
    \hline
    Parameter & Fiducial value & Sampling range & Widened range (R5--R8) \\
    \hline
    $\Omega_c$ & $0.27$ & $[0.19,0.35]$ & $[0.11,0.43]$\\
    $\sigma_8$ & $0.83$ & $[0.79,0.87]$ & $[0.75,0.91]$\\
    $\Omega_b$ & $0.045$ & $[0.01,0.08]$ & $[0.01,0.115]$\\
    $h$ & $0.67$ & $[0.50,0.84]$ & $[0.33,1.01]$\\
    $n_s$ & $0.966$ & $[0.90,1.02]$ & $[0.84,1.08]$\\
    $w_0$ & $-1$ & $[-1.5,-0.5]$ & $[-2.0,0.0]$\\
    $w_a$ & $0$ & $[-2,2]$ & $[-4,4]$\\
    $m_i$ validation, all samples
    & $0$
    & order $0.1$; implemented as $[-0.1,0.1]$
    & --\\
    $m_{{\rm OIV},i}$ baseline
    & $0$
    & order $10^{-3}$; implemented as $[-10^{-3},10^{-3}]$
    & --\\
    $m_{{\rm SKA},i}$ baseline
    & $0$
    & order $0.1$; implemented as $[-0.1,0.1]$
    & --\\
    \hline
    \end{tabular}
\end{table}

\FloatBarrier
\section*{CR\textsc{edi}T Roles}
We list here the roles and contributions of the authors according to the Contributor Roles Taxonomy (CRediT)\footnote{\url{https://credit.niso.org/}}.
\\

\noindent\textbf{Roberto Ingrao}: Conceptualization (equal), Data curation (lead), Formal analysis (lead), Investigation (lead), Methodology (lead),
Software (lead), Validation (lead), Visualization (lead), Writing - original draft (lead), Writing - review \& editing (equal).\\
\textbf{Stefano Camera}: Conceptualization (equal), Formal analysis (supporting), Investigation (supporting), Methodology (supporting), Project
administration (lead), Supervision (lead), Writing - review \& editing (equal).\\
\textbf{Ian Harrison}: Conceptualization (equal), Supervision (supporting), Writing - original draft (supporting), Writing - review \& editing
(equal).
\acknowledgments

RI and SC acknowledge support from the Italian Ministry of University and Research (\textsc{mur}), PRIN 2022 `EXSKALIBUR -- \emph{Euclid}-Cross-SKA:
Likelihood Inference Building for Universe's Research', Grant No.\ 20222BBYB9, CUP D53D2300252 0006, and from the European Union -- Next Generation
EU. We thank Marco Raveri for useful suggestions on the multi-tracer validation tests and on the interpretation of sampler-level fluctuations.

\paragraph{Data availability.}
The posterior samples and forecast configuration files underlying this article will be shared on reasonable request to the corresponding author.

\bibliographystyle{JHEP}
\bibliography{ska_wl_iv_ads_matched}

@ARTICLE{2003MNRAS.344.1307B,
       author = {{Bacon}, D.~J. and {Taylor}, A.~N.},
        title = "{Mapping the 3D dark matter potential with weak shear}",
      journal = {\mnras},
         year = 2003,
        month = oct,
       volume = {344},
       number = {4},
        pages = {1307-1326},
          doi = {10.1046/j.1365-8711.2003.06922.x},
archivePrefix = {arXiv},
       eprint = {astro-ph/0212266},
 primaryClass = {astro-ph},
       adsurl = {https://ui.adsabs.harvard.edu/abs/2003MNRAS.344.1307B}
}

@ARTICLE{2004MNRAS.353.1176T,
       author = {{Taylor}, A.~N. and {Bacon}, D.~J. and {Gray}, M.~E. and {Wolf}, C. and {Meisenheimer}, K. and {Dye}, S. and {Borch}, A. and {Kleinheinrich}, M. and {Kovacs}, Z. and {Wisotzki}, L.},
        title = "{Mapping the 3D dark matter with weak lensing in COMBO-17}",
      journal = {\mnras},
         year = 2004,
        month = oct,
       volume = {353},
       number = {4},
        pages = {1176-1196},
          doi = {10.1111/j.1365-2966.2004.08138.x},
archivePrefix = {arXiv},
       eprint = {astro-ph/0402095},
 primaryClass = {astro-ph},
       adsurl = {https://ui.adsabs.harvard.edu/abs/2004MNRAS.353.1176T}
}

@ARTICLE{2008JCAP...04..013A,
       author = {{Amendola}, Luca and {Kunz}, Martin and {Sapone}, Domenico},
        title = "{Measuring the dark side (with weak lensing)}",
      journal = {\jcap},
         year = 2008,
        month = apr,
       volume = {2008},
       number = {4},
          eid = {013},
        pages = {013},
          doi = {10.1088/1475-7516/2008/04/013},
archivePrefix = {arXiv},
       eprint = {0704.2421},
 primaryClass = {astro-ph},
       adsurl = {https://ui.adsabs.harvard.edu/abs/2008JCAP...04..013A}
}

@ARTICLE{2013PhRvL.110o1103C,
       author = {{Camera}, Stefano and {Nishizawa}, Atsushi},
        title = "{Beyond Concordance Cosmology with Magnification of Gravitational-Wave Standard Sirens}",
      journal = {\prl},
         year = 2013,
        month = apr,
       volume = {110},
       number = {15},
          eid = {151103},
        pages = {151103},
          doi = {10.1103/PhysRevLett.110.151103},
archivePrefix = {arXiv},
       eprint = {1303.5446},
 primaryClass = {astro-ph.CO},
       adsurl = {https://ui.adsabs.harvard.edu/abs/2013PhRvL.110o1103C}
}

@ARTICLE{2004ApJ...617..794C,
       author = {{Chang}, Tzu-Ching and {Refregier}, Alexandre and {Helfand}, David J.},
        title = "{Weak Lensing by Large-Scale Structure with the FIRST Radio Survey}",
      journal = {\apj},
         year = 2004,
        month = dec,
       volume = {617},
       number = {2},
        pages = {794-810},
          doi = {10.1086/425491},
archivePrefix = {arXiv},
       eprint = {astro-ph/0408548},
 primaryClass = {astro-ph},
       adsurl = {https://ui.adsabs.harvard.edu/abs/2004ApJ...617..794C}
}

@ARTICLE{2016MNRAS.456.3100D,
       author = {{Demetroullas}, C. and {Brown}, M.~L.},
        title = "{Cross-correlation cosmic shear with the SDSS and VLA FIRST surveys}",
      journal = {\mnras},
         year = 2016,
        month = mar,
       volume = {456},
       number = {3},
        pages = {3100-3118},
          doi = {10.1093/mnras/stv2876},
archivePrefix = {arXiv},
       eprint = {1507.05977},
 primaryClass = {astro-ph.CO},
       adsurl = {https://ui.adsabs.harvard.edu/abs/2016MNRAS.456.3100D}
}

@ARTICLE{2016MNRAS.463.3686B,
       author = {{Bonaldi}, Anna and {Harrison}, Ian and {Camera}, Stefano and {Brown}, Michael L.},
        title = "{SKA weak lensing- II. Simulated performance and survey design considerations}",
      journal = {\mnras},
         year = 2016,
        month = dec,
       volume = {463},
       number = {4},
        pages = {3686-3698},
          doi = {10.1093/mnras/stw2104},
archivePrefix = {arXiv},
       eprint = {1601.03948},
 primaryClass = {astro-ph.CO},
       adsurl = {https://ui.adsabs.harvard.edu/abs/2016MNRAS.463.3686B}
}

@ARTICLE{EuclidMissionOverview,
       author = {{Euclid Collaboration} and {Mellier}, Y. and others},
        title = "{Euclid. I. Overview of the Euclid mission}",
      journal = {\aap},
         year = 2025,
        month = may,
       volume = {697},
          eid = {A1},
        pages = {A1},
          doi = {10.1051/0004-6361/202450810},
archivePrefix = {arXiv},
       eprint = {2405.13491},
 primaryClass = {astro-ph.CO},
       adsurl = {https://ui.adsabs.harvard.edu/abs/2025A%26A...697A...1E}
}

@ARTICLE{EuclidWideSurvey,
       author = {{Euclid Collaboration} and {Scaramella}, R. and {Amiaux}, J. and {Mellier}, Y. and {Burigana}, C. and {Carvalho}, C.~S. and {Cuillandre}, J. -C. and {Da Silva}, A. and {Derosa}, A. and {Dinis}, J. and {Maiorano}, E. and {Maris}, M. and {Tereno}, I. and {Laureijs}, R.},
        title = "{Euclid preparation. I. The Euclid Wide Survey}",
      journal = {\aap},
         year = 2022,
        month = jun,
       volume = {662},
          eid = {A112},
        pages = {A112},
          doi = {10.1051/0004-6361/202141938},
archivePrefix = {arXiv},
       eprint = {2108.01201},
 primaryClass = {astro-ph.CO},
       adsurl = {https://ui.adsabs.harvard.edu/abs/2022A%26A...662A.112E}
}

@ARTICLE{LSSTDESC2018,
       author = {{The LSST Dark Energy Science Collaboration} and {Mandelbaum}, Rachel and {Eifler}, Tim and {Hlo{\v{z}}ek}, Ren{\'e}e and {Collett}, Thomas and {Gawiser}, Eric and {Scolnic}, Daniel and {Alonso}, David and {Awan}, Humna and {Biswas}, Rahul and {Blazek}, Jonathan and {Burchat}, Patricia and {Chisari}, Nora Elisa and {Dell'Antonio}, Ian and {Digel}, Seth and {Frieman}, Josh and {Goldstein}, Daniel A. and {Hook}, Isobel and {Ivezi{\'c}}, {\v{Z}}eljko and {Kahn}, Steven M. and {Kamath}, Sowmya and {Kirkby}, David and {Kitching}, Thomas and {Krause}, Elisabeth and {Leget}, Pierre-Fran{\c{c}}ois and {Marshall}, Philip J. and {Meyers}, Joshua and {Miyatake}, Hironao and {Newman}, Jeffrey A. and {Nichol}, Robert and {Rykoff}, Eli and {Sanchez}, F. Javier and {Slosar}, An{\v{z}}e and {Sullivan}, Mark and {Troxel}, M.~A.},
        title = "{The LSST Dark Energy Science Collaboration (DESC) Science Requirements Document}",
      journal = {arXiv e-prints},
         year = 2018,
        month = sep,
          eid = {arXiv:1809.01669},
        pages = {arXiv:1809.01669},
          doi = {10.48550/arXiv.1809.01669},
archivePrefix = {arXiv},
       eprint = {1809.01669},
 primaryClass = {astro-ph.CO},
       adsurl = {https://ui.adsabs.harvard.edu/abs/2018arXiv180901669T}
}

@ARTICLE{SKACosmologyScienceWorkingGroup2020,
       author = {{SKA Cosmology Science Working Group} and {Bacon}, David J. and {Battye}, Richard A. and {Bull}, Philip and {Camera}, Stefano and {Ferreira}, Pedro G. and {Harrison}, Ian and {Parkinson}, David and {Pourtsidou}, Alkistis and {Santos}, M{\'a}rio G. and {Wolz}, Laura and {Abdalla}, Filipe and {Akrami}, Yashar and {Alonso}, David and {Andrianomena}, Sambatra and {Ballardini}, Mario and {Bernal}, Jos{\'e} Luis and {Bertacca}, Daniele and {Bengaly}, Carlos A.~P. and {Bonaldi}, Anna and {Bonvin}, Camille and {Brown}, Michael L. and {Chapman}, Emma and {Chen}, Song and {Chen}, Xuelei and {Cunnington}, Steven and {Davis}, Tamara M. and {Dickinson}, Clive and {Fonseca}, Jos{\'e} and {Grainge}, Keith and {Harper}, Stuart and {Jarvis}, Matt J. and {Maartens}, Roy and {Maddox}, Natasha and {Padmanabhan}, Hamsa and {Pritchard}, Jonathan R. and {Raccanelli}, Alvise and {Rivi}, Marzia and {Roychowdhury}, Sambit and {Sahl{\'e}n}, Martin and {Schwarz}, Dominik J. and {Siewert}, Thilo M. and {Viel}, Matteo and {Villaescusa-Navarro}, Francisco and {Xu}, Yidong and {Yamauchi}, Daisuke and {Zuntz}, Joe},
        title = "{Cosmology with Phase 1 of the Square Kilometre Array Red Book 2018: Technical specifications and performance forecasts}",
      journal = {\pasa},
         year = 2020,
        month = mar,
       volume = {37},
          eid = {e007},
        pages = {e007},
          doi = {10.1017/pasa.2019.51},
archivePrefix = {arXiv},
       eprint = {1811.02743},
 primaryClass = {astro-ph.CO},
       adsurl = {https://ui.adsabs.harvard.edu/abs/2020PASA...37....7S}
}

@ARTICLE{Smail1994,
       author = {{Smail}, I. and {Ellis}, R.~S. and {Fitchett}, M.~J.},
        title = "{Gravitational lensing of distant field galaxies by rich clusters - I. Faint galaxy redshift distributions.}",
      journal = {\mnras},
         year = 1994,
        month = sep,
       volume = {270},
        pages = {245-270},
          doi = {10.1093/mnras/270.2.245},
archivePrefix = {arXiv},
       eprint = {astro-ph/9402048},
 primaryClass = {astro-ph},
       adsurl = {https://ui.adsabs.harvard.edu/abs/1994MNRAS.270..245S}
}

@article{nautilus,
    author = {Lange, Johannes U},
    title = "{nautilus: boosting Bayesian importance nested sampling with deep learning}",
    journal = {Monthly Notices of the Royal Astronomical Society},
    volume = {525},
    number = {2},
    pages = {3181-3194},
    year = {2023},
    month = {08},
    doi = {10.1093/mnras/stad2441},
    url = {https://doi.org/10.1093/mnras/stad2441},
    eprint = {https://academic.oup.com/mnras/article-pdf/525/2/3181/51331635/stad2441.pdf},
}

@ARTICLE{EuclidLensMC2024,
       author = {{Euclid Collaboration} and {Congedo}, G. and {Miller}, L. and {Taylor}, A.~N. and {Cross}, N. and {Duncan}, C.~A.~J. and {Kitching}, T. and {Martinet}, N. and {Matthew}, S. and {Schrabback}, T. and {Tewes}, M. and {Welikala}, N.},
        title = "{Euclid preparation. LIII. LensMC, weak lensing cosmic shear measurement with forward modelling and Markov Chain Monte Carlo sampling}",
      journal = {\aap},
         year = 2024,
        month = nov,
       volume = {691},
          eid = {A319},
        pages = {A319},
          doi = {10.1051/0004-6361/202450617},
archivePrefix = {arXiv},
       eprint = {2405.00669},
 primaryClass = {astro-ph.CO},
       adsurl = {https://ui.adsabs.harvard.edu/abs/2024A%26A...691A.319E}
}

@ARTICLE{Jansen2024ShearCal,
       author = {{Jansen}, H. and {Tewes}, M. and {Schrabback}, T. and {Euclid Collaboration}},
        title = "{Euclid: Improving the efficiency of weak lensing shear bias calibration. Pixel noise cancellation and the response method on trial}",
      journal = {\aap},
         year = 2024,
        month = mar,
       volume = {683},
          eid = {A240},
        pages = {A240},
          doi = {10.1051/0004-6361/202347833},
archivePrefix = {arXiv},
       eprint = {2401.08239},
 primaryClass = {astro-ph.CO},
       adsurl = {https://ui.adsabs.harvard.edu/abs/2024A%26A...683A.240J}
}

@ARTICLE{Chisari2019,
       author = {{Chisari}, Nora Elisa and {Alonso}, David and {Krause}, Elisabeth and
         {Leonard}, C. Danielle and {Bull}, Philip and {Neveu}, Jérémy and
         {Villarreal}, Antonio and {Singh}, Sukhdeep and {McClintock}, Thomas and
         {Ellison}, John and {Du}, Zilong and {Zuntz}, Joe and {Mead}, Alexander and
         {Joudaki}, Shahab and {Lorenz}, Christiane S. and {Tr{\"o}ster}, Tilman and
         {Sanchez}, Javier and {Lange}, Florian and {Bocquet}, Sebastian and
         {Kirkby}, David and {Slosar}, An{\v{z}}e and {Moser}, Ben and
         {Hearin}, Andrew and {Krause}, Elisabeth and {LSST Dark Energy Science Collaboration}},
        title = "{Core Cosmology Library: Precision Cosmological Predictions for LSST}",
      journal = {\apjs},
         year = 2019,
        month = may,
       volume = {242},
       number = {1},
          eid = {2},
        pages = {2},
          doi = {10.3847/1538-4365/ab1658},
archivePrefix = {arXiv},
       eprint = {1812.05995},
 primaryClass = {astro-ph.CO},
       adsurl = {https://ui.adsabs.harvard.edu/abs/2019ApJS..242....2C}
}

@ARTICLE{EisensteinHu1998,
       author = {{Eisenstein}, Daniel J. and {Hu}, Wayne},
        title = "{Baryonic Features in the Matter Transfer Function}",
      journal = {\apj},
         year = 1998,
        month = mar,
       volume = {496},
       number = {2},
        pages = {605-614},
          doi = {10.1086/305424},
archivePrefix = {arXiv},
       eprint = {astro-ph/9709112},
 primaryClass = {astro-ph},
       adsurl = {https://ui.adsabs.harvard.edu/abs/1998ApJ...496..605E}
}

@ARTICLE{Smith2003,
       author = {{Smith}, R.~E. and {Peacock}, J.~A. and {Jenkins}, A. and
         {White}, S.~D.~M. and {Frenk}, C.~S. and {Pearce}, F.~R. and
         {Thomas}, P.~A. and {Efstathiou}, G. and {Couchman}, H.~M.~P.},
        title = "{Stable clustering, the halo model and non-linear cosmological power spectra}",
      journal = {\mnras},
         year = 2003,
        month = jun,
       volume = {341},
       number = {4},
        pages = {1311-1332},
          doi = {10.1046/j.1365-8711.2003.06503.x},
archivePrefix = {arXiv},
       eprint = {astro-ph/0207664},
 primaryClass = {astro-ph},
       adsurl = {https://ui.adsabs.harvard.edu/abs/2003MNRAS.341.1311S}
}

@ARTICLE{Takahashi2012,
       author = {{Takahashi}, Ryuichi and {Sato}, Masanori and {Nishimichi}, Takahiro and
         {Taruya}, Atsushi and {Oguri}, Masamune},
        title = "{Revising the Halofit Model for the Nonlinear Matter Power Spectrum}",
      journal = {\apj},
         year = 2012,
        month = dec,
       volume = {761},
       number = {2},
          eid = {152},
        pages = {152},
          doi = {10.1088/0004-637X/761/2/152},
archivePrefix = {arXiv},
       eprint = {1208.2701},
 primaryClass = {astro-ph.CO},
       adsurl = {https://ui.adsabs.harvard.edu/abs/2012ApJ...761..152T}
}

@ARTICLE{Blanchard2020,
       author = {{Euclid Collaboration} and {Blanchard}, A. and {Camera}, S. and
         {Carbone}, C. and {Cardone}, V.~F. and {Casas}, S. and {Clesse}, S. and
         {Ili{\'c}}, S. and {Kilbinger}, M. and {Kitching}, T. and
         {Kunz}, M. and {Lacasa}, F. and {Linder}, E. and {Majerotto}, E. and
         {Markovi{\v{c}}}, K. and {Martinelli}, M. and {Pettorino}, V. and
         {Pourtsidou}, A. and {Sakr}, Z. and {Sapone}, D. and {Tutusaus}, I. and
         {Yankelevich}, V. and {others}},
        title = "{Euclid preparation. VII. Forecast validation for Euclid cosmological probes}",
      journal = {\aap},
         year = 2020,
        month = oct,
       volume = {642},
          eid = {A191},
        pages = {A191},
          doi = {10.1051/0004-6361/201936980},
archivePrefix = {arXiv},
       eprint = {1910.09273},
 primaryClass = {astro-ph.CO},
       adsurl = {https://ui.adsabs.harvard.edu/abs/2020A&A...642A.191E}
}

@ARTICLE{ForemanMackey2013,
       author = {{Foreman-Mackey}, Daniel and {Hogg}, David W. and {Lang}, Dustin and
         {Goodman}, Jonathan},
        title = "{emcee: The MCMC Hammer}",
      journal = {\pasp},
         year = 2013,
        month = mar,
       volume = {125},
       number = {925},
        pages = {306},
          doi = {10.1086/670067},
archivePrefix = {arXiv},
       eprint = {1202.3665},
 primaryClass = {astro-ph.IM},
       adsurl = {https://ui.adsabs.harvard.edu/abs/2013PASP..125..306F}
}

@ARTICLE{2013MNRAS.429..661M,
       author = {{Massey}, Richard and {Hoekstra}, Henk and {Kitching}, Thomas and {Rhodes}, Jason and {Cropper}, Mark and {Amiaux}, J{\'e}r{\^o}me and {Harvey}, David and {Mellier}, Yannick and {Meneghetti}, Massimo and {Miller}, Lance and {Paulin-Henriksson}, St{\'e}phane and {Pires}, Sandrine and {Scaramella}, Roberto and {Schrabback}, Tim},
        title = "{Origins of weak lensing systematics, and requirements on future instrumentation (or knowledge of instrumentation)}",
      journal = {\mnras},
         year = 2013,
        month = feb,
       volume = {429},
       number = {1},
        pages = {661-678},
          doi = {10.1093/mnras/sts371},
archivePrefix = {arXiv},
       eprint = {1210.7690},
 primaryClass = {astro-ph.CO},
       adsurl = {https://ui.adsabs.harvard.edu/abs/2013MNRAS.429..661M}
}

@ARTICLE{2018ARA&A..56..393M,
       author = {{Mandelbaum}, Rachel},
        title = "{Weak Lensing for Precision Cosmology}",
      journal = {\araa},
         year = 2018,
        month = sep,
       volume = {56},
        pages = {393-433},
          doi = {10.1146/annurev-astro-081817-051928},
archivePrefix = {arXiv},
       eprint = {1710.03235},
 primaryClass = {astro-ph.CO},
       adsurl = {https://ui.adsabs.harvard.edu/abs/2018ARA&A..56..393M}
}

@ARTICLE{2006MNRAS.368.1323H,
       author = {{Heymans}, Catherine and {Van Waerbeke}, Ludovic and {Bacon}, David and {Berge}, Joel and {Bernstein}, Gary and {Bertin}, Emmanuel and {Bridle}, Sarah and {Brown}, Michael L. and {Clowe}, Douglas and {Dahle}, H{\r{a}}kon and {Erben}, Thomas and {Gray}, Meghan and {Hetterscheidt}, Marco and {Hoekstra}, Henk and {Hudelot}, Patrick and {Jarvis}, Mike and {Kuijken}, Konrad and {Margoniner}, Vera and {Massey}, Richard and {Mellier}, Yannick and {Nakajima}, Reiko and {Refregier}, Alexandre and {Rhodes}, Jason and {Schrabback}, Tim and {Wittman}, David},
        title = "{The Shear Testing Programme - I. Weak lensing analysis of simulated ground-based observations}",
      journal = {\mnras},
         year = 2006,
        month = may,
       volume = {368},
       number = {3},
        pages = {1323-1339},
          doi = {10.1111/j.1365-2966.2006.10198.x},
archivePrefix = {arXiv},
       eprint = {astro-ph/0506112},
 primaryClass = {astro-ph},
       adsurl = {https://ui.adsabs.harvard.edu/abs/2006MNRAS.368.1323H}
}

@ARTICLE{2007MNRAS.376...13M,
       author = {{Massey}, Richard and {Heymans}, Catherine and {Berg{\'e}}, Joel and {Bernstein}, Gary and {Bridle}, Sarah and {Clowe}, Douglas and {Dahle}, H{\r{a}}kon and {Ellis}, Richard and {Erben}, Thomas and {Hetterscheidt}, Marco and {High}, F. William and {Hirata}, Christopher and {Hoekstra}, Henk and {Hudelot}, Patrick and {Jarvis}, Mike and {Johnston}, David and {Kuijken}, Konrad and {Margoniner}, Vera and {Mandelbaum}, Rachel and {Mellier}, Yannick and {Nakajima}, Reiko and {Paulin-Henriksson}, Stephane and {Peeples}, Molly and {Roat}, Chris and {Refregier}, Alexandre and {Rhodes}, Jason and {Schrabback}, Tim and {Schirmer}, Mischa and {Seljak}, Uro{\v{s}} and {Semboloni}, Elisabetta and {van Waerbeke}, Ludovic},
        title = "{The Shear Testing Programme 2: Factors affecting high-precision weak-lensing analyses}",
      journal = {\mnras},
         year = 2007,
        month = mar,
       volume = {376},
       number = {1},
        pages = {13-38},
          doi = {10.1111/j.1365-2966.2006.11315.x},
archivePrefix = {arXiv},
       eprint = {astro-ph/0608643},
 primaryClass = {astro-ph},
       adsurl = {https://ui.adsabs.harvard.edu/abs/2007MNRAS.376...13M}
}

@ARTICLE{2015MNRAS.450.2963M,
       author = {{Mandelbaum}, Rachel and {Rowe}, Barnaby and {Armstrong}, Robert and {Bard}, Deborah and {Bertin}, Emmanuel and {Bosch}, James and {Boutigny}, Dominique and {Courbin}, Frederic and {Dawson}, William A. and {Donnarumma}, Annamaria and {Fenech Conti}, Ian and {Gavazzi}, Rapha{\"e}l and {Gentile}, Marc and {Gill}, Mandeep S.~S. and {Hogg}, David W. and {Huff}, Eric M. and {Jee}, M. James and {Kacprzak}, Tomasz and {Kilbinger}, Martin and {Kuntzer}, Thibault and {Lang}, Dustin and {Luo}, Wentao and {March}, Marisa C. and {Marshall}, Philip J. and {Meyers}, Joshua E. and {Miller}, Lance and {Miyatake}, Hironao and {Nakajima}, Reiko and {Ngol{\'e} Mboula}, Fred Maurice and {Nurbaeva}, Guldariya and {Okura}, Yuki and {Paulin-Henriksson}, St{\'e}phane and {Rhodes}, Jason and {Schneider}, Michael D. and {Shan}, Huanyuan and {Sheldon}, Erin S. and {Simet}, Melanie and {Starck}, Jean-Luc and {Sureau}, Florent and {Tewes}, Malte and {Zarb Adami}, Kristian and {Zhang}, Jun and {Zuntz}, Joe},
        title = "{GREAT3 results - I. Systematic errors in shear estimation and the impact of real galaxy morphology}",
      journal = {\mnras},
         year = 2015,
        month = jul,
       volume = {450},
       number = {3},
        pages = {2963-3007},
          doi = {10.1093/mnras/stv781},
archivePrefix = {arXiv},
       eprint = {1412.1825},
 primaryClass = {astro-ph.CO},
       adsurl = {https://ui.adsabs.harvard.edu/abs/2015MNRAS.450.2963M}
}

@ARTICLE{2017MNRAS.467.1627F,
       author = {{Fenech Conti}, I. and {Herbonnet}, R. and {Hoekstra}, H. and {Merten}, J. and {Miller}, L. and {Viola}, M.},
        title = "{Calibration of weak-lensing shear in the Kilo-Degree Survey}",
      journal = {\mnras},
         year = 2017,
        month = may,
       volume = {467},
       number = {2},
        pages = {1627-1651},
          doi = {10.1093/mnras/stx200},
archivePrefix = {arXiv},
       eprint = {1606.05337},
 primaryClass = {astro-ph.CO},
       adsurl = {https://ui.adsabs.harvard.edu/abs/2017MNRAS.467.1627F}
}

@ARTICLE{2019A&A...627A..59E,
       author = {{Euclid Collaboration} and {Martinet}, N. and {Schrabback}, T. and {Hoekstra}, H. and {Tewes}, M. and {Herbonnet}, R. and {Schneider}, P. and {Hernandez-Martin}, B. and {Taylor}, A.~N. and {Brinchmann}, J. and {Carvalho}, C.~S. and {Castellano}, M. and {Congedo}, G. and {Gillis}, B.~R. and {Jullo}, E. and {K{\"u}mmel}, M. and {Ligori}, S. and {Lilje}, P.~B. and {Padilla}, C. and {Paris}, D. and {Peacock}, J.~A. and {Pilo}, S. and {Pujol}, A. and {Scott}, D. and {Toledo-Moreo}, R.},
        title = "{Euclid preparation. IV. Impact of undetected galaxies on weak-lensing shear measurements}",
      journal = {\aap},
         year = 2019,
        month = jul,
       volume = {627},
          eid = {A59},
        pages = {A59},
          doi = {10.1051/0004-6361/201935187},
archivePrefix = {arXiv},
       eprint = {1902.00044},
 primaryClass = {astro-ph.CO},
       adsurl = {https://ui.adsabs.harvard.edu/abs/2019A&A...627A..59E}
}

@ARTICLE{2022MNRAS.509.3371M,
       author = {{MacCrann}, N. and {Becker}, M.~R. and {McCullough}, J. and {Amon}, A. and {Gruen}, D. and {Jarvis}, M. and {Choi}, A. and {Troxel}, M.~A. and {Sheldon}, E. and {Yanny}, B. and {Herner}, K. and {Dodelson}, S. and {Zuntz}, J. and {Eckert}, K. and {Rollins}, R.~P. and {Varga}, T.~N. and {Bernstein}, G.~M. and {Gruendl}, R.~A. and {Harrison}, I. and {Hartley}, W.~G. and {Sevilla-Noarbe}, I. and {Pieres}, A. and {Bridle}, S.~L. and {Myles}, J. and {Alarcon}, A. and {Everett}, S. and {S{\'a}nchez}, C. and {Huff}, E.~M. and {Tarsitano}, F. and {Gatti}, M. and {Secco}, L.~F. and {Abbott}, T.~M.~C. and {Aguena}, M. and {Allam}, S. and {Annis}, J. and {Bacon}, D. and {Bertin}, E. and {Brooks}, D. and {Burke}, D.~L. and {Carnero Rosell}, A. and {Carrasco Kind}, M. and {Carretero}, J. and {Costanzi}, M. and {Crocce}, M. and {Pereira}, M.~E.~S. and {De Vicente}, J. and {Desai}, S. and {Diehl}, H.~T. and {Dietrich}, J.~P. and {Doel}, P. and {Eifler}, T.~F. and {Ferrero}, I. and {Fert{\'e}}, A. and {Flaugher}, B. and {Fosalba}, P. and {Frieman}, J. and {Garc{\'\i}a-Bellido}, J. and {Gaztanaga}, E. and {Gerdes}, D.~W. and {Giannantonio}, T. and {Gschwend}, J. and {Gutierrez}, G. and {Hinton}, S.~R. and {Hollowood}, D.~L. and {Honscheid}, K. and {James}, D.~J. and {Lahav}, O. and {Lima}, M. and {Maia}, M.~A.~G. and {March}, M. and {Marshall}, J.~L. and {Martini}, P. and {Melchior}, P. and {Menanteau}, F. and {Miquel}, R. and {Mohr}, J.~J. and {Morgan}, R. and {Muir}, J. and {Ogando}, R.~L.~C. and {Palmese}, A. and {Paz-Chinch{\'o}n}, F. and {Plazas}, A.~A. and {Rodriguez-Monroy}, M. and {Roodman}, A. and {Samuroff}, S. and {Sanchez}, E. and {Scarpine}, V. and {Serrano}, S. and {Smith}, M. and {Soares-Santos}, M. and {Suchyta}, E. and {Swanson}, M.~E.~C. and {Tarle}, G. and {Thomas}, D. and {To}, C. and {Wilkinson}, R.~D. and {Wilkinson}, R.~D. and {DES Collaboration}},
        title = "{Dark Energy Survey Y3 results: blending shear and redshift biases in image simulations}",
      journal = {\mnras},
         year = 2022,
        month = jan,
       volume = {509},
       number = {3},
        pages = {3371-3394},
          doi = {10.1093/mnras/stab2870},
archivePrefix = {arXiv},
       eprint = {2012.08567},
 primaryClass = {astro-ph.CO},
       adsurl = {https://ui.adsabs.harvard.edu/abs/2022MNRAS.509.3371M}
}

@ARTICLE{2023A&A...670A.100L,
       author = {{Li}, Shun-Sheng and {Kuijken}, Konrad and {Hoekstra}, Henk and {Miller}, Lance and {Heymans}, Catherine and {Hildebrandt}, Hendrik and {van den Busch}, Jan Luca and {Wright}, Angus H. and {Yoon}, Mijin and {Bilicki}, Maciej and {Bravo}, Mat{\'\i}as and {Lagos}, Claudia del P.},
        title = "{KiDS-Legacy calibration: Unifying shear and redshift calibration with the SKiLLS multi-band image simulations}",
      journal = {\aap},
         year = 2023,
        month = feb,
       volume = {670},
          eid = {A100},
        pages = {A100},
          doi = {10.1051/0004-6361/202245210},
archivePrefix = {arXiv},
       eprint = {2210.07163},
 primaryClass = {astro-ph.CO},
       adsurl = {https://ui.adsabs.harvard.edu/abs/2023A&A...670A.100L}
}

@ARTICLE{2017arXiv170202600H,
       author = {{Huff}, Eric and {Mandelbaum}, Rachel},
        title = "{Metacalibration: Direct Self-Calibration of Biases in Shear Measurement}",
      journal = {arXiv e-prints},
         year = 2017,
        month = feb,
          eid = {arXiv:1702.02600},
        pages = {arXiv:1702.02600},
          doi = {10.48550/arXiv.1702.02600},
archivePrefix = {arXiv},
       eprint = {1702.02600},
 primaryClass = {astro-ph.CO},
       adsurl = {https://ui.adsabs.harvard.edu/abs/2017arXiv170202600H}
}

@ARTICLE{2017ApJ...841...24S,
       author = {{Sheldon}, Erin S. and {Huff}, Eric M.},
        title = "{Practical Weak-lensing Shear Measurement with Metacalibration}",
      journal = {\apj},
         year = 2017,
        month = may,
       volume = {841},
       number = {1},
          eid = {24},
        pages = {24},
          doi = {10.3847/1538-4357/aa704b},
archivePrefix = {arXiv},
       eprint = {1702.02601},
 primaryClass = {astro-ph.CO},
       adsurl = {https://ui.adsabs.harvard.edu/abs/2017ApJ...841...24S}
}

@ARTICLE{2025JCAP...07..001K,
       author = {{Kalaja}, A. and {Harrison}, I. and {Coulton}, William R.},
        title = "{Cosmology and source redshift distributions from combining radio weak lensing with CMB lensing}",
      journal = {\jcap},
         year = 2025,
        month = jul,
       volume = {2025},
       number = {7},
          eid = {001},
        pages = {001},
          doi = {10.1088/1475-7516/2025/07/001},
archivePrefix = {arXiv},
       eprint = {2412.14713},
 primaryClass = {astro-ph.CO},
       adsurl = {https://scixplorer.org/abs/2025JCAP...07..001K}
}

@techreport{seethapuram_sridhar_2026_22827615,
  author       = {Seethapuram Sridhar, Sarrvesh and
                  {SKAO Science Operations} and
                  Breen, Shari and
                  Whittley, Stuart and
                  Ball, Lewis},
  title        = {{SKAO} Staged Delivery, Array Assemblies and Layouts},
  institution  = {SKA Observatory},
  type         = {Technical Report},
  number       = {SKAO-TEL-0002299, Revision 05},
  month        = sep,
  year         = 2026,
  doi          = {10.5281/zenodo.22827615},
}

@ARTICLE{2020ApJ...902..138S,
       author = {{Sheldon}, Erin S. and {Becker}, Matthew R. and {MacCrann}, Niall and {Jarvis}, Michael},
        title = "{Mitigating Shear-dependent Object Detection Biases with Metacalibration}",
      journal = {\apj},
         year = 2020,
        month = oct,
       volume = {902},
       number = {2},
          eid = {138},
        pages = {138},
          doi = {10.3847/1538-4357/abb595},
archivePrefix = {arXiv},
       eprint = {1911.02505},
 primaryClass = {astro-ph.CO},
       adsurl = {https://ui.adsabs.harvard.edu/abs/2020ApJ...902..138S}
}

@ARTICLE{2017PhRvD..95l3512S,
       author = {{Schaan}, Emmanuel and {Krause}, Elisabeth and {Eifler}, Tim and {Dor{\'e}}, Olivier and {Miyatake}, Hironao and {Rhodes}, Jason and {Spergel}, David N.},
        title = "{Looking through the same lens: Shear calibration for LSST, Euclid, and WFIRST with stage 4 CMB lensing}",
      journal = {\prd},
         year = 2017,
        month = jun,
       volume = {95},
       number = {12},
          eid = {123512},
        pages = {123512},
          doi = {10.1103/PhysRevD.95.123512},
archivePrefix = {arXiv},
       eprint = {1607.01761},
 primaryClass = {astro-ph.CO},
       adsurl = {https://ui.adsabs.harvard.edu/abs/2017PhRvD..95l3512S}
}

@INPROCEEDINGS{2015aska.confE..23B,
       author = {{Brown}, M. and {Bacon}, D. and {Camera}, S. and {Harrison}, I. and {Joachimi}, B. and {Metcalf}, R.~B. and {Pourtsidou}, A. and {Takahashi}, K. and {Zuntz}, J. and {Abdalla}, F.~B. and {Bridle}, S. and {Jarvis}, M. and {Kitching}, T. and {Miller}, L. and {Patel}, P.},
        title = "{Weak gravitational lensing with the Square Kilometre Array}",
    booktitle = {Advancing Astrophysics with the Square Kilometre Array (AASKA14)},
         year = 2015,
        month = apr,
          eid = {23},
        pages = {23},
          doi = {10.22323/1.215.0023},
archivePrefix = {arXiv},
       eprint = {1501.03828},
 primaryClass = {astro-ph.CO},
       adsurl = {https://ui.adsabs.harvard.edu/abs/2015aska.confE..23B}
}

@ARTICLE{2016MNRAS.463.3674H,
       author = {{Harrison}, Ian and {Camera}, Stefano and {Zuntz}, Joe and {Brown}, Michael L.},
        title = "{SKA weak lensing - I. Cosmological forecasts and the power of radio-optical cross-correlations}",
      journal = {\mnras},
         year = 2016,
        month = dec,
       volume = {463},
       number = {4},
        pages = {3674-3685},
          doi = {10.1093/mnras/stw2082},
archivePrefix = {arXiv},
       eprint = {1601.03947},
 primaryClass = {astro-ph.CO},
       adsurl = {https://ui.adsabs.harvard.edu/abs/2016MNRAS.463.3674H}
}

@ARTICLE{2017MNRAS.464.4747C,
       author = {{Camera}, Stefano and {Harrison}, Ian and {Bonaldi}, Anna and {Brown}, Michael L.},
        title = "{SKA weak lensing - III. Added value of multiwavelength synergies for the mitigation of systematics}",
      journal = {\mnras},
         year = 2017,
        month = feb,
       volume = {464},
       number = {4},
        pages = {4747-4760},
          doi = {10.1093/mnras/stw2688},
archivePrefix = {arXiv},
       eprint = {1606.03451},
 primaryClass = {astro-ph.CO},
       adsurl = {https://ui.adsabs.harvard.edu/abs/2017MNRAS.464.4747C}
}

@ARTICLE{2016MNRAS.463.1881R,
       author = {{Rivi}, M. and {Miller}, L. and {Makhathini}, S. and {Abdalla}, F.~B.},
        title = "{Radio weak lensing shear measurement in the visibility domain - I. Methodology}",
      journal = {\mnras},
         year = 2016,
        month = dec,
       volume = {463},
       number = {2},
        pages = {1881-1890},
          doi = {10.1093/mnras/stw2041},
archivePrefix = {arXiv},
       eprint = {1603.04784},
 primaryClass = {astro-ph.IM},
       adsurl = {https://ui.adsabs.harvard.edu/abs/2016MNRAS.463.1881R}
}

@ARTICLE{2018MNRAS.476.2053R,
       author = {{Rivi}, M. and {Miller}, L.},
        title = "{Radio weak lensing shear measurement in the visibility domain - II. Source extraction}",
      journal = {\mnras},
         year = 2018,
        month = may,
       volume = {476},
       number = {2},
        pages = {2053-2062},
          doi = {10.1093/mnras/sty371},
archivePrefix = {arXiv},
       eprint = {1709.01827},
 primaryClass = {astro-ph.IM},
       adsurl = {https://ui.adsabs.harvard.edu/abs/2018MNRAS.476.2053R}
}

@ARTICLE{2011MNRAS.410.2057B,
       author = {{Brown}, Michael L. and {Battye}, Richard A.},
        title = "{Polarization as an indicator of intrinsic alignment in radio weak lensing}",
      journal = {\mnras},
         year = 2011,
        month = jan,
       volume = {410},
       number = {3},
        pages = {2057-2074},
          doi = {10.1111/j.1365-2966.2010.17583.x},
archivePrefix = {arXiv},
       eprint = {1005.1926},
 primaryClass = {astro-ph.CO},
       adsurl = {https://ui.adsabs.harvard.edu/abs/2011MNRAS.410.2057B}
}

@ARTICLE{2011ApJ...735L..23B,
       author = {{Brown}, Michael L. and {Battye}, Richard A.},
        title = "{Mapping the Dark Matter with Polarized Radio Surveys}",
      journal = {\apjl},
         year = 2011,
        month = jul,
       volume = {735},
       number = {1},
          eid = {L23},
        pages = {L23},
          doi = {10.1088/2041-8205/735/1/L23},
archivePrefix = {arXiv},
       eprint = {1101.5157},
 primaryClass = {astro-ph.CO},
       adsurl = {https://ui.adsabs.harvard.edu/abs/2011ApJ...735L..23B}
}

@ARTICLE{2015MNRAS.451..383W,
       author = {{Whittaker}, Lee and {Brown}, Michael L. and {Battye}, Richard A.},
        title = "{Separating weak lensing and intrinsic alignments using radio observations}",
      journal = {\mnras},
         year = 2015,
        month = jul,
       volume = {451},
       number = {1},
        pages = {383-399},
          doi = {10.1093/mnras/stv993},
archivePrefix = {arXiv},
       eprint = {1503.00061},
 primaryClass = {astro-ph.CO},
       adsurl = {https://ui.adsabs.harvard.edu/abs/2015MNRAS.451..383W}
}

@ARTICLE{2018MNRAS.474..460W,
       author = {{Whittaker}, Lee and {Battye}, Richard A. and {Brown}, Michael L.},
        title = "{Measuring cosmic shear and birefringence using resolved radio sources}",
      journal = {\mnras},
         year = 2018,
        month = feb,
       volume = {474},
       number = {1},
        pages = {460-477},
          doi = {10.1093/mnras/stx2750},
archivePrefix = {arXiv},
       eprint = {1702.01700},
 primaryClass = {astro-ph.CO},
       adsurl = {https://ui.adsabs.harvard.edu/abs/2018MNRAS.474..460W}
}

@ARTICLE{1997A&A...322....1B,
       author = {{Bernardeau}, F. and {van Waerbeke}, L. and {Mellier}, Y.},
        title = "{Weak lensing statistics as a probe of {$\Omega$} and power spectrum}",
      journal = {\aap},
         year = 1997,
        month = jun,
       volume = {322},
        pages = {1-18},
          doi = {10.48550/arXiv.astro-ph/9609122},
archivePrefix = {arXiv},
       eprint = {astro-ph/9609122},
 primaryClass = {astro-ph},
       adsurl = {https://ui.adsabs.harvard.edu/abs/1997A&A...322....1B}
}

@ARTICLE{1997ApJ...484..560J,
       author = {{Jain}, Bhuvnesh and {Seljak}, Uro{\v{s}}},
        title = "{Cosmological Model Predictions for Weak Lensing: Linear and Nonlinear Regimes}",
      journal = {\apj},
         year = 1997,
        month = jul,
       volume = {484},
       number = {2},
        pages = {560-573},
          doi = {10.1086/304372},
archivePrefix = {arXiv},
       eprint = {astro-ph/9611077},
 primaryClass = {astro-ph},
       adsurl = {https://ui.adsabs.harvard.edu/abs/1997ApJ...484..560J}
}

@ARTICLE{2022MNRAS.511.3844H,
       author = {{Hill}, Alexander D. and {Crain}, Robert A. and {McCarthy}, Ian G. and {Brown}, Shaun T.},
        title = "{Intrinsic alignments of the extended radio continuum emission of galaxies in the EAGLE simulations}",
      journal = {\mnras},
         year = 2022,
        month = apr,
       volume = {511},
       number = {3},
        pages = {3844-3862},
          doi = {10.1093/mnras/stac304},
archivePrefix = {arXiv},
       eprint = {2201.04644},
 primaryClass = {astro-ph.GA},
       adsurl = {https://ui.adsabs.harvard.edu/abs/2022MNRAS.511.3844H}
}

@ARTICLE{2016MNRAS.463.3339T,
       author = {{Tunbridge}, Ben and {Harrison}, Ian and {Brown}, Michael L.},
        title = "{Radio-optical galaxy shape correlations in the COSMOS field}",
      journal = {\mnras},
         year = 2016,
        month = dec,
       volume = {463},
       number = {3},
        pages = {3339-3353},
          doi = {10.1093/mnras/stw2224},
archivePrefix = {arXiv},
       eprint = {1607.02875},
 primaryClass = {astro-ph.GA},
       adsurl = {https://ui.adsabs.harvard.edu/abs/2016MNRAS.463.3339T}
}

@ARTICLE{2019MNRAS.488.5420H,
       author = {{Hillier}, Tom and {Brown}, Michael L. and {Harrison}, Ian and {Whittaker}, Lee},
        title = "{Radio-optical galaxy shape and shear correlations in the COSMOS field using 3 GHz VLA observations}",
      journal = {\mnras},
         year = 2019,
        month = oct,
       volume = {488},
       number = {4},
        pages = {5420-5436},
          doi = {10.1093/mnras/stz2098},
archivePrefix = {arXiv},
       eprint = {1810.01220},
 primaryClass = {astro-ph.CO},
       adsurl = {https://ui.adsabs.harvard.edu/abs/2019MNRAS.488.5420H}
}

@ARTICLE{2020MNRAS.495.1737H,
       author = {{Harrison}, Ian and {Brown}, Michael L. and {Tunbridge}, Ben and {Thomas}, Daniel B. and {Hillier}, Tom and {Thomson}, A.~P. and {Whittaker}, Lee and {Abdalla}, Filipe B. and {Battye}, Richard A. and {Bonaldi}, Anna and {Camera}, Stefano and {Casey}, Caitlin M. and {Demetroullas}, Constantinos and {Hales}, Christopher A. and {Jackson}, Neal J. and {Kay}, Scott T. and {Manning}, Sinclaire M. and {Peters}, Aaron and {Riseley}, Christopher J. and {Watson}, Robert A. and {SuperCLASS Collaboration}},
        title = "{SuperCLASS - III. Weak lensing from radio and optical observations in Data Release 1}",
      journal = {\mnras},
         year = 2020,
        month = jun,
       volume = {495},
       number = {2},
        pages = {1737-1759},
          doi = {10.1093/mnras/staa696},
archivePrefix = {arXiv},
       eprint = {2003.01736},
 primaryClass = {astro-ph.CO},
       adsurl = {https://ui.adsabs.harvard.edu/abs/2020MNRAS.495.1737H}
}

@ARTICLE{2025A&A...700A.250L,
       author = {{Liu}, Jinyi and {van Weeren}, Reinout and {R{\"o}ttgering}, Huub and {Kuijken}, Konrad},
        title = "{Prospects for radio weak lensing: Studies using LOFAR observations in the ELAIS-N1 field}",
      journal = {\aap},
         year = 2025,
        month = aug,
       volume = {700},
          eid = {A250},
        pages = {A250},
          doi = {10.1051/0004-6361/202554446},
archivePrefix = {arXiv},
       eprint = {2506.20845},
 primaryClass = {astro-ph.CO},
       adsurl = {https://ui.adsabs.harvard.edu/abs/2025A&A...700A.250L}
}

@ARTICLE{2018MNRAS.473..937D,
       author = {{Demetroullas}, C. and {Brown}, M.~L.},
        title = "{Galaxy-galaxy and galaxy-cluster lensing with the SDSS and FIRST surveys}",
      journal = {\mnras},
         year = 2018,
        month = jan,
       volume = {473},
       number = {1},
        pages = {937-952},
          doi = {10.1093/mnras/stx2366},
archivePrefix = {arXiv},
       eprint = {1610.03492},
 primaryClass = {astro-ph.GA},
       adsurl = {https://ui.adsabs.harvard.edu/abs/2018MNRAS.473..937D}
}

@INCOLLECTION{2026aask.bookE.116H,
       author = {{Harrison}, Ian and {Ingrao}, Roberto and {Camera}, Stefano and {Cress}, Catherine and {Pandey-Pommier}, Mamta and {Sakr}, Ziad and {Uhlemann}, Cora},
        title = "{Weak Lensing with SKAO: Cosmic Shear Cosmology}",
    booktitle = {Advancing Astrophysics with the SKA I},
         year = 2026,
       editor = {{Bonaldi}, Anna and {Bourke}, Tyler L. and {Hartley}, Philippa and {An}, Tao and {Audard}, Marc and {Bayandina}, Olga and {Bellomo}, Nicola and {Bianchi}, Eleonora and {Burgay}, Marta and {Callingham}, Joseph and {Camera}, Stefano and {Casasola}, Viviana and {Cuciti}, Virginia and {Cole}, Philippa and {Gupta}, Neeraj and {Hale}, Catherine L. and {Harrison}, Ian and {Hessels}, Jason and {Huege}, Tim and {Joshi}, Bhal Chandra and {Karastergiou}, Aris and {Liu}, Adrian and {Miller-Jones}, James and {Mao}, S.~A. and {Moldon}, Javier and {Morabito}, Leah K. and {Mulrey}, Katharine and {O'Sullivan}, Shane and {Oberoi}, Divya and {Pisano}, D.~J. and {Rajwade}, Kaustubh and {Sargent}, Mark T. and {Sharma}, Rohit and {Spinelli}, Marta and {Sun}, Xiaohui and {Tabatabaei}, Fatemeh and {Trott}, Cathryn and {van Loon}, Jacco Th. and {Vernstrom}, Tessa and {Lal}, Dharam and {Wagg}, Jeff and {Wang}, Jing and {Wang}, Ke and {Wedemeyer}, Sven and {West}, Jennifer and {Woudt}, Patrick and {Yang}, Jun and {Zucca}, Pietro},
          eid = {116},
        pages = {116},
          doi = {10.48550/arXiv.2606.25583},
       adsurl = {https://ui.adsabs.harvard.edu/abs/2026aask.bookE.116H}
}

\end{document}